\documentclass[pra,aps,amsfonts,superscriptaddress,notitlepage,nofootinbib,longbibliography,twocolumn,10pt]{revtex4-2}

\usepackage[utf8]{inputenc}
\usepackage[inline]{enumitem} 
\usepackage{anyfontsize}
\usepackage{amsmath,amssymb,amsfonts, amsthm,mathtools,dsfont,relsize}
\usepackage{microtype} 
\usepackage{soul} 
\usepackage{setspace} 

\usepackage{graphicx}
\usepackage[dvipsnames]{xcolor} 

\usepackage{newtxtext} 
\usepackage[smallerops]{newtxmath} 

\usepackage{braket}

\usepackage{stmaryrd} 

\DeclareMathAlphabet{\mathcal}{OMS}{cmsy}{m}{n}
\DeclareMathAlphabet{\mathsf}{OT1}{cmss}{m}{n}

\usepackage[colorlinks={true},
linkcolor={BrickRed},     
citecolor={MidnightBlue}, 
urlcolor={PineGreen},     
bookmarks={true}, pdftitle={GOE noise}, pdffitwindow={true}, pdfpagetransition =
{Fade}, pdfcenterwindow={true} ]{hyperref} 

\newcommand\spin[0]{s}

\DeclareSymbolFont{largesymbolstx}{OMX}{txex}{m}{n}
\DeclareMathSymbol{\txintop}{\mathop}{largesymbolstx}{"52}
\DeclareMathOperator{\var}{var}
\DeclareRobustCommand\int{\txintop\nolimits}

\renewcommand{\lambda}{\lambdaup}

\newcommand{\TRev}{\Theta}

\usepackage{xspace}
\newcommand{\textT}{%
T\xspace%
}

\newcommand{\TChan}{\mathcal{\mathcal{T}}}

\newcommand{\intd}[1]{\thed #1 \,} 

\newcommand{\Complex}{\mathbb{C}} 

\newcommand{\ketbra}[2]{\left| #1 \middle\rangle \hspace{-0.4mm}\middle\langle #2 \right|}

\usepackage{amsmath,amssymb,amsfonts,mathtools,dsfont,relsize}
\usepackage{microtype} 
\usepackage{graphicx}

\usepackage{amsthm}

\usepackage{soul} 

\usepackage[dvipsnames]{xcolor}
\usepackage{stmaryrd} 
\usepackage{suffix} 
\usepackage{comment}
\usepackage{xpatch}
\makeatletter
\patchcmd{\@ssect@ltx}
    {\addcontentsline{toc}{#1}{\protect\numberline{}#8}}
    {}
    {}
    {}
\makeatother

\renewcommand{\thesection}{\arabic{section}}
\renewcommand{\thesubsection}{\thesection.\arabic{subsection}}
\renewcommand{\thesubsubsection}{\thesubsection.\arabic{subsubsection}}
\makeatletter
\renewcommand{\p@subsection}{}
\def\l@subsubsection#1#2{}
\makeatother

\makeatletter
\g@addto@macro\bfseries{\boldmath}
\makeatother

\newcommand{\vpd}[0]{\vphantom{\dagger}}
\newcommand{\vps}[0]{\vphantom{*}}
\newcommand{\vpp}[0]{\vphantom{\prime}}

\DeclarePairedDelimiter{\floor}{\lfloor}{\rfloor}

\DeclarePairedDelimiter{\abs}{\lvert}{\rvert}
\DeclarePairedDelimiter{\expval}{\langle}{\rangle}

\newcommand{\ii}[0]{\mathrm{i}}
\newcommand{\ee}[0]{\mathrm{e}}
\newcommand{\bvec}[1]{\boldsymbol{#1}}

\newcommand{\thed}[0]{\mathrm{d}}

\newcommand{\kron}[1]{\delta_{#1}}

\newcommand{\ident}[0]{\mathds{1}}

\newcommand{\Reals}{\mathbb{R}}
\newcommand{\Comps}{\mathbb{C}}
\newcommand{\Ints}{\mathbb{Z}}
\newcommand{\Nats}{\mathbb{N}}

\newcommand{\Orth}[1]{\mathrm{O}({#1})}
\newcommand{\SOrth}[1]{\mathrm{SO}({#1})}
\newcommand{\Unitary}[1]{\mathrm{U}({#1})}
\newcommand{\SU}[1]{\mathrm{SU}({#1})}

\newcommand{\Symp}[1]{\mathrm{Sp}({#1})}

\newcommand{\Order}[1]{\mathsf{O}({#1})}

\newcommand{\wg}[3]{\operatorname{Wg}_\mathsf{#1}(#2, #3)}

\DeclareMathOperator{\erfi}{erfi}

\catcode`,\active

\catcode`\,12

\catcode`,\active

\catcode`\,12

\newcommand{\KBop}[2]{\left| {#1} \middle\rangle \hspace{-0.4mm} \middle\langle {#2} \right|}
\newcommand{\inprod}[2]{ \left\langle {#1} \middle| {#2} \right\rangle}
\newcommand{\matel}[3]{\left\langle {#1} \middle| {#2} \middle| {#3} \right\rangle}
\WithSuffix\newcommand\matel*[3]{\langle {#1} | {#2} | {#3} \rangle}

\DeclareMathOperator*{\tr}{tr}
\DeclareMathOperator*{\trace}{tr}

\newcommand{\trp}{\mathrm{T}}

\DeclareMathOperator*{\pfaffian}{pf}

\newcommand{\Hilbert}[0]{\mathcal{H}}

\DeclareMathOperator{\expec}{\mathbb{E}}

\makeatletter
\g@addto@macro\bfseries{\boldmath}
\makeatother

\begin{document}

\title{Exact analytic toolbox for quantum dynamics with tunable noise strength II\texorpdfstring{: \\}{:} time-reversal symmetry}

\author{Mert
Okyay\,\href{https://orcid.org/0000-0002-5883-4919}{\includegraphics[width=6.5pt]{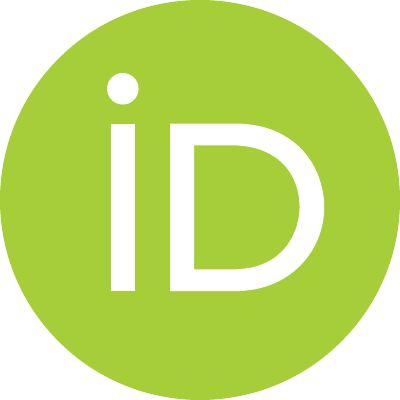}}}
\affiliation{Department of Physics and Center for Theory of Quantum Matter, University of Colorado Boulder, Boulder, Colorado 80309 USA}
\author{Oliver Hart}
\affiliation{Department of Physics and Center for Theory of Quantum Matter, University of Colorado Boulder, Boulder, Colorado 80309 USA}
\author{Rahul Nandkishore}
\affiliation{Department of Physics and Center for Theory of Quantum Matter, University of Colorado Boulder, Boulder, Colorado 80309 USA}
\author{Aaron J. Friedman}
\affiliation{Department of Physics and Center for Theory of Quantum Matter, University of Colorado Boulder, Boulder, Colorado 80309 USA}
\affiliation{National Institute of Standards and Technology, Boulder, Colorado 80305, USA}

\begin{abstract}
    \setstretch{1.1}
    We build upon previous work establishing an exact analytic toolbox for characterizing quantum systems subject to noise with tunable strength. Here, we consider time-reversal-symmetric noise, which is generically captured by unitary evolution under a random Hamiltonian drawn from the Gaussian Orthogonal Ensemble (GOE) or Gaussian Symplectic Ensemble (GSE), depending on the microscopic degrees of freedom. We compute average channels corresponding to noisy, time-reversal symmetric evolution, along with variances to diagnose ``typicality'' of the average. These quantities are computed in terms of spectral form factors for the respective ensembles, which we compute exactly for arbitrary dimension. The channels include terms not present in the absence of time-reversal symmetry, which affect the symmetric and antisymmetric parts of an operator differently. We also comment on the analogous channels generated by noisy dynamics with more general symmetries. 
\end{abstract}

\maketitle



\section{Introduction}

As experimental control over quantum systems continues to improve, understanding the impact of noise on quantum dynamics has become increasingly important. A crucial area of research is the development of strategies for mitigating and correcting errors that arise due to noise in noisy, intermediate-scale quantum (NISQ) devices~\cite{QC_book, PreskillSupreme, Preskill2018quantumcomputing}. One challenge is identifying models that are useful in practice. For example, the Lindblad description of open quantum systems is generally not well suited to the gate-based protocols common to quantum computation~\cite{lindblad1973entropy, Lindblad, QC_book, OpenSysBook, DecoherenceBook, AQM}. Meanwhile, the stochastic models common to numerical simulations are not conducive to analytical studies. Additionally, the common tool of Pauli-stochastic noise~\cite{Markov_QEC} generally does not capture generic gate-level errors~\cite{Greenbaum_2017}. The other common method of using depolarizing channels generally does not capture the structure present in the physical errors, while a full accounting of those errors -- e.g., using gate-set tomography~\cite{RobinGST} -- is expected to be prohibitively costly. 

Accordingly, there is a need for an analytical framework that captures the effects of noisy quantum operations in a manner that is both tractable and compatible with some level of structure. In Ref.~\citenum{GUEChannels}, we introduced an alternative approach, where we considered quantum dynamics generated by a random Hamiltonian drawn from the Gaussian Unitary Ensemble (GUE)~\cite{MehtaRMT}, such that averaging over the GUE Hamiltonian leads to a quantum channel with tunable noise strength. This framework can also be imbued with structure to capture a range of symmetries and constraints in a universal manner. 

However, certain types of structure must be accounted for at the level of the ensemble itself. A prime example of this corresponds to \emph{time-reversal symmetry} (\textT ), which is an important consideration in understanding the behavior of physical systems. In quantum mechanics, time-reversal symmetry is represented by an antiunitary operator that can be written as the product of a unitary operator and complex conjugation. The presence of time-reversal symmetry constrains the ensemble of Hamiltonians that model noise, where the appropriate ensemble is dictated by the representation of time-reversal symmetry realized by the microscopic degrees of freedom. For integer-spin representations, the Gaussian Orthogonal Ensemble (GOE) is relevant, while for half-odd-integer spin representations, the Gaussian Symplectic Ensemble (GSE) is applicable~\cite{MehtaRMT}. 

In this work, we present an analytical toolbox for describing quantum dynamics in the presence of noisy, time-reversal symmetric unitary channels with tunable strength. By drawing the Hamiltonian that generates unitary evolution from the GOE or GSE, we can analytically evaluate the average evolution of any density matrix operator, as well as higher moments like the variance. Compared to \textT-breaking noise modeled by the GUE, the \textT-symmetric channels include an additional term (proportional to the transpose of the operator or density matrix), which does not appear to have been discussed in the literature heretofore. As in Ref.~\citenum{GUEChannels}, the channels are determined by the spectral form factor~\cite{RMT_SFF, YoshidaSFF, ShenkerRMT, CDLC1,  U1FRUC, ConstrainedRUC, MIPT} of the relevant ensemble, which we compute exactly. Also, as in Ref.~\citenum{GUEChannels}, it is straightforward to add structure -- such as symmetries and constraints -- in addition to \textT~\cite{GUEChannels}. Our results provide a framework for constructing models of noise that are motivated by unifying principles such as universality and symmetries -- both unitary and antiunitary -- while retaining analytical and numerical convenience.

\section{Time-reversal-Symmetric Random Dynamics}
\label{sec:TR_dynamics}
We consider noisy quantum dynamics that are symmetric under time reversal \textT, which sends $t$ to $-t$.
We refer to such dynamics as time-reversal symmetric or \textT~even. 
Below, we review the time-reversal operator $\TRev$, which is captured by an antiunitary operator~\cite{MehtaRMT, HaakeChaos}, and how it is constructed in various types of quantum mechanical systems. 
We then discuss the construction of ensembles of \textT-even Hamiltonians. 

\subsection{Time-reversal operator and the Hamiltonian}
\label{sec:TR_Hamiltonian}

A closed quantum system evolving unitarily under a Hamiltonian $H$ is time-reversal symmetric (T even) if there exists an antiunitary operator $\TRev$ satisfying $\TRev^2 = \pm \ident$ and $[\TRev,H]=0$~\cite{Wigner_Trev, HaakeChaos, MehtaRMT}. 
Below, we review how to construct the operator $\TRev$ given a physical system of interest and motivate its general features using examples.

The exact form of the operator $\TRev$ depends on the physical system being considered, and is constructed so as to ensure that quantum observables transform correctly under time reversal~\cite{Wigner_Trev, HaakeChaos}. 
In particular, the observables should transform under \textT~in the same manner as their classical counterparts. Thus, the conventional definition of the time-reversal operator $\TRev$ satisfies $\TChan(x) = \TRev x \TRev^\dagger = x$ and $\TChan(p) = \TRev p \TRev^\dagger = -p$, e.g. 
Since $p = - \ii \partial_x$, this is fulfilled by the choice $\TRev = K$, where $K$ is the antiunitary operator corresponding to complex conjugation. 

More generally, we constrain the form of $\TRev$ by demanding that, when the Hamiltonian $H$ is \textT even, the Schr\"odinger equation is invariant under changing the direction of time. 
First, $\TRev$ must preserve the length of state vectors $\ket{\psi}$, and is thus unitary or antiunitary. 
Next, we define $\tau = -t$ and $\ket{\psi(\tau)} = \TRev \ket{\psi(t)}$; applying $\TRev$ to the Schr\"odinger equation from the left leads to $\TRev ( \ii \partial_{\tau} ) \TRev^\dagger \ket{\psi(\tau)} = H \ket{\psi(\tau)}$. 
For the Schr\"odinger equation to be invariant under \textT, we require that $\TRev \ii \TRev^{\dagger} = -\ii$, meaning that  $\TRev$ is \emph{antiunitary}. 
Importantly, every antiunitary operator can be written in the form
\begin{equation}
\label{eq:timeReversalState}
    \TRev = U K \, ,~~
\end{equation}
where $K$ is the antiunitary operator corresponding to complex conjugation and $U$ is a unitary operator.

Before discussing $\TRev$ further, we first briefly review the properties of the charge-conjugation operator $K$. 
As an antilinear operator, $K$ satisfies $\expval{K u, K v} = \expval{v,u}$ and $\expval{u, K v} = \expval{K^\dagger v, u}$ for any vectors $u,v \in \Hilbert$. 
Furthermore, consider an operator
\begin{equation}
    \label{eq:consider this}
    H = \sum_{m,n=1}^{N} H^{\vps}_{mn} \KBop{m}{n} ~
\end{equation}
in the basis $\{\ket{m}\}$, where $H^{\,}_{mn} = \expval{m,Hn}$. In this basis, $K$ acts on $H$ as element-wise complex conjugation -- i.e.,
\begin{equation}
\label{eq:complexConjugationOperator}
    \mathcal{K}(H) \coloneqq K H K^\dagger = \sum_{m,n=1}^{N} H^{*}_{mn} \KBop{m}{n} \eqqcolon H^* \, , ~~
\end{equation}
where $*$ denotes complex conjugation.
As a result, $\mathcal{K}^2 (H) = H$ for any operator $H$, $K^2$ is unitary, and $K K^\dagger = K^\dagger K = \ident$.

Combining the results above for complex conjugation with the general expression for the time-reversal operator $\TRev$~\eqref{eq:timeReversalState}, we find that the \emph{time-reversed version} of an operator $H$~\eqref{eq:consider this} is 

\begin{equation}
\label{eq:timeReversalOperator}
    \TChan (H) = \TRev H \TRev^\dagger = U \mathcal{K}(H) U^\dagger = U H^* U^{\dagger} \, ,~~
\end{equation}
which is equivalent to complex conjugation~\eqref{eq:complexConjugationOperator} in the basis $\{\ket{m}\}$, up to conjugation by the unitary $U$.
Like complex conjugation, time reversal is involutory (i.e., $\Ints_2$ valued), meaning that $\TChan^2 (O) = O$ for all operators $O$. 
This immediately implies that $\TRev^2 \propto \ident$, while antiunitarity of $\TRev$ implies unitarity of $\TRev^2$; hence, $\TRev^2 = \ee^{\ii \varphi} \ident$. However, demanding that $\TRev^{-1} \TRev^3$ has a unique value requires that $\TRev^2 = U^* U = U U^* = \pm \ident$, which implies that $U = U^{\trp}$ is symmetric when $UU^* = +\ident$, while $U = - U^{\trp}$ is \emph{anti}symmeric when $U U^* = - \ident$.

Determining the time-reversal operator $\TRev$ amounts to picking the basis $\{ \ket{m} \}$ in which to define complex conjugation $K$ and specifying the unitary $U$. 
We note that this choice is not unique -- any choice of basis for $K$ and unitary $U$ that leads to the correct transformation of observables under $\TRev$~\eqref{eq:timeReversalOperator} is valid.
As noted above, the particular form of $\TRev$ is determined by the microscopic degrees of freedom and observables of interest. For the simple harmonic oscillator, whose Hilbert space is $\mathcal{H}  = L^2 (\Reals) = \ell^2 (\Nats)$, $\TRev$ is defined in the position basis $\{ \ket{x}\}$ or number basis $\{\ket{n}\}$ with $U = \ident$, so that $U U^* = + \ident$. This ensures that $\TChan(x) = x$ and $\TChan (p) = -p$, since $x$ is real in both bases ($x = \int \intd{x}  x \, \KBop{x}{x}  = (a + a^\dagger)/\sqrt{2}$), while $p$ is imaginary in both bases ($\smash{p = - \ii \partial_x = \ii (a^\dagger - a)/\sqrt{2}}$). 

By default, $K$ and $\TRev$ are defined in the basis of any \textT-even observables. 
For a one-dimensional quantum mechanical system with the Hilbert space $\Hilbert = L^2 (\Reals)$, e.g., the simple harmonic oscillator, it is common to define $K$ in the eigenbasis of the position operator $x$, taking $U=\ident$. 
As an aside, we note that one may also define $\TRev = K$ in the basis of the number operator $N = a^\dagger a \propto p^2 + \omega^2 x^2$, in which case $x = (a + a^\dagger)/\sqrt{2}$ is preserved while $p = \ii (a^\dagger - a)/\sqrt{2}$ switches sign. 

However, there exist quantum systems in which all of the obvious observables are odd under time reversal. 
A particularly common example is a quantum spin, which transforms as an irreducible representation (irrep) of the rotation group $\SOrth{3}$ or the special unitary group $\SU{2}$. 
A spin-$\spin$ degree of freedom is represented on the Hilbert space $\Hilbert = \Comps^{2\spin + 1}$, and the operators $J_i$ correspond to the $i$th component of the orbital, spin, or total angular momentum.
These operators satisfy $[J_i,J_j]=\ii \epsilon_{ijk} J_k$ and $J_x^2+J_y^2+J_z^2 = \spin (\spin + 1) \ident$. 
One typically works in the eigenbasis $\ket{\spin,m}$ of $J_z$, where $J_z \ket{\spin,m} = m \ket{\spin,m}$ for $m \in \{-\spin,1-\spin,\dots,\spin-1,\spin\}$.
Because angular momentum is always \textT odd, we require that \textT~acts as
\begin{equation}
\label{eq:angular momentum T}
    \TChan(J_i) = \TRev J_i \TRev^\dagger = - J_i\, , ~
\end{equation}
for all three components of angular momentum $i \in \{x,y,z\}$.

The properties of spin systems under time reversal strongly depend on whether $\spin$ is an integer or half an odd integer. 
In fact, $\TRev$~\eqref{eq:timeReversalState} acts on the $J_z$ eigenstates according to
\begin{equation}
\label{eq:T on spin states}
    \TRev \ket{\spin,m} = (-1)^{\spin-m} \ket{\spin,-m} \, ,~~
\end{equation}
where the requirement that $\TRev : m \mapsto - m$ follows from the fact that $\TRev : J_i \mapsto -J_i$, while the overall phase derives from ensuring consistent action of the raising and lowering operators $J_{\pm} = J_x \pm \ii J_y$ -- which are also \textT~odd -- where $J_{\pm} \ket{\spin,m} = \ket{\spin,m\pm 1}$ except for the cases $m = \pm \spin$, where $J_{\pm} \ket{\spin,\pm \spin} = 0$.

It immediately follows that $\TRev^2$ acts in this basis as
\begin{align}
\label{eq:spin sign relation}
    \TRev^2 \ket{\spin,m} = U U^* \ket{\spin,m} = (-1)^{2 \spin} \ket{\spin,m} \, ,~
\end{align}
i.e., $U U^* = + \ident$ for integer $\spin$ and $U U^* = -\ident$ for half-integer $\spin$. Another way to see this is to consider the irreps that correspond to integer versus half-odd-integer spin $\spin$. When $\spin$ is an integer, the operators $J_i$ may be interpreted as an irrep of $\SU{2}$ \emph{or} $\SOrth{3}$. Importantly, $\SOrth{3}$ admits purely real representations -- corresponding to orthogonal matrices -- which we multiply by $\pm \ii$ to ensure the canonical commutation relation is satisfied. 
As a result, there is always an irrep of $\SOrth{3}$ for which $U = \ident$. 
However, we stress that these purely real (imaginary) representations are not common in the context of quantum mechanics, where one uses the irreps of $\SU{2}$.

When the operators $J_i$ form an irrep of $\SU{2}$ -- which is the only possibility $\spin$ is half an odd integer --  they cannot all be purely real (or purely imaginary). 
In this case, we define all operators -- including complex conjugation $K$ -- in the eigenbasis $\ket{\spin,m}$ of $J_z$. 
In this case, $J_x$ and $J_z$ are purely real with $J_y$ purely imaginary, and oddness under \textT~\eqref{eq:angular momentum T} requires that
\begin{equation}
    \label{eq:angular momentum U}
    \TRev = U K =  \exp ( \ii \pi J_y ) K \, , ~
\end{equation}
where the rotation by $J_y$ ensures that $J_x$ and $J_z$ change sign, while $K$ ensures that $J_y$ changes sign. 
This convention for $\TRev$ 
applies to all representations of $\SU{2}$. 
Using the definition above~\eqref{eq:angular momentum U}, one can explicitly verify that $UU^* = U^* U = + \ident$ for integer $\spin$  and $U U^* = U^* U = - \ident$ for half-integer $\spin$.

Other degrees of freedom can be treated on a similar footing, including those relevant to near-term quantum devices. 
For atomic systems -- e.g., neutral atoms and trapped ions -- one defines $\TRev$~\eqref{eq:timeReversalState} in the basis of electronic energy levels (i.e., $n,\ell,m$), where $K$ is defined in the position basis. In general, $U = \exp( \ii \pi J_y) $ acts on the $\ket{\ell,m}$ part of the electronic state according to \eqref{eq:T on spin states}, while the principle quantum number $n$ determines the energy, and is thus \textT~even. 
If one considers the motional modes of ions and molecules, then  \textT is again defined in the position basis. 
Likewise, systems of superconducting qubits are modeled in analogy to the simple harmonic oscillator, with a pair of conjugate variables. One defines $\TRev$ in the basis of the \textT-even operator (e.g., charge or number of Cooper pairs), which ensures that the conjugate, \textT-odd operator (e.g., phase or magnetic flux) changes sign under \textT.

Finally, we note that certain systems require \emph{unconventional} definitions of time reversal \textT. Time reversal \textT is said to be \emph{conventional} if it changes the sign of $\ii$, $p$, and $J_i$ while preserving all other operators~\cite{HaakeChaos}; all other definitions of \textT are said to be unconventional. In certain systems, one must define $\TRev$ to ensure that certain terms that would conventionally be \textT even change sign under \textT, and vice versa. While unconventional definitions of \textT are most common in the presence of external magnetic fields, we note that there is no universal rule: There exist Hamiltonians involving an external magnetic field that require a conventional definition of \textT and there exist Hamiltonians involving only the variables $x$ and $p$ that require an unconventional definition of \textT. 
Details of the experiment guide whether the definition of \textT~is conventional or unconventional, but this has no bearing on whether $U U^* = \pm \ident$, e.g. 

\subsection{Ensembles capturing universality}
\label{sec:T ensembles}

We now consider ensembles $\mathcal{E}$ of random \textT-symmetric  Hamiltonians $H$. 
As noted in Sec.~\ref{sec:TR_Hamiltonian}, a Hamiltonian $H$ is \textT~even if there exists an antiunitary operator $\TRev$ such that $\TChan (H) = \TRev^\dagger H \TRev = H$ and $\TRev^2 = \pm \ident$.
We constrain the ensembles of \textT-even Hamiltonians $\mathcal{E}$ for both of the cases $\TRev^2 = \pm \ident$.

The ensemble $\mathcal{E}$ is defined by a probability density function (PDF) $P_{\mathcal{E}}(H)$ that is invariant under rotations by elements of some subgroup $\mathsf{R}$ of the unitary group -- i.e., 
\begin{equation}\label{eq:rotInv}
    P_\mathcal{E}(H) = P_\mathcal{E}(V H V^\dagger) \quad \forall \, V \in \mathsf{R} \, ,~~
\end{equation}
where the rotation group $\mathsf{R}$ is determined by symmetries (e.g., time reversal) and must include the matrix $V_H$ that diagonalizes the Hamiltonian $H$ in a given basis. 
Below, we identify the correct choice of $\mathsf{R}$ for \textT-even $H$ in the cases $\TRev^2 = \pm \ident$.

We require rotation invariance of $P_\mathcal{E}(H)$ so that the corresponding ensemble $\mathcal{E}$ is ``universal'' in some sense~\cite{GUEChannels}. 
Because the group $\mathsf{R}$ contains all rotations that preserve the spectrum of $H$ and its properties under \textT, all \textT-even Hamiltonians with the same spectrum are equiprobable when $P_\mathcal{E}(H)$ satisfies \eqref{eq:rotInv}. 
In this sense, rotation-invariant ensembles are more generic because they do not include additional constraints. 
We further note that, under mild constraints on the distribution of matrix entries, the low moments of spectral distributions correspond exactly to those of rotation-invariant ensembles, in the limit of large Hilbert-space dimension.
When additional symmetries or constraints are present, they are taken into account by adding additional block structure to $H$, where each block is independently sampled from a rotation-invariant PDF. 

In the absence of any symmetries, $\mathsf{R}$ is simply the unitary group $\Unitary{N}$ acting on $\Hilbert = \Comps^{N}$, so that $\mathcal{E}$ is a unitary ensemble -- e.g., the GUE~\cite{GUEChannels,MehtaRMT,eynardRMT,BouchaudRMT}. However, in the presence of time-reversal symmetry \textT, 
$\mathsf{R}$ is either the orthogonal group $\Orth{N}$ acting on $\Hilbert = \Comps^{N}$, the (unitary) symplectic group $\Symp{N}$ acting on $\Hilbert = \Comps^{2N}$, or a subset of $\Symp{N}$, as we discuss below. We note that the toolbox we develop also extends to chiral and particle-hole symmetry, which, together with \textT, define the ten Altland-Zirnbauer random-matrix classes~\cite{AZensembles}.

\subsubsection{Ensembles for \texorpdfstring{$\TRev^2 = +\ident$}{+1 case}}
\label{sec:ensembles for +1}

We first consider the case $\TRev^2 = U U^* = + \ident$. In this scenario, $U^{\dagger} = U^*$, and so $U = U^{\trp}$ is \emph{symmetric}. 
Any symmetric unitary matrix $U$ has the Takagi factorization $U = V V^{\trp}$ for some unitary $V$. Next, consider the time-reversal operator $\TRev$~\eqref{eq:timeReversalState} in a new basis defined by a unitary $W$ -- i.e.,
\begin{align}
\label{eq:new T Ortho}
    \TRev' &= W^\dagger (V V^{\trp} ) K W = W^\dagger V (V^{\dagger} W )^* K \, ,~~
\end{align}
so that choosing $W = V$ leads to $\TRev' = K$. 

Thus, when $\TRev^2 = + \ident$, there always exists a basis in which $\TRev = K$. In that basis, a Hamiltonian $H$ is \textT even if
\begin{equation}\label{eq:H=Hstar}
    H = H^*\, .
\end{equation}
A generic Hamiltonian $H$ is defined by a set of eigenvalues $E_i \in \Reals$ and a unitary matrix $U \in \Unitary{N}$ that diagonalizes $H$ in a particular basis according to $H = U^{\dagger} D U$, where $D_{ij} = E_i \kron{i,j}$ is the diagonal matrix of eigenvalues of $H$. When $H = H^* = H^{\trp}$ is also symmetric, the diagonalizing matrix $U$ is not only unitary but an \emph{orthogonal} matrix $O \in \Orth{N}$, such that $H = O^{\trp} D O$, where $O$ has purely real entries and $O^{\trp} O = \ident$. 
Moreover, any two \textT-even Hamiltonians $H$ and $H'$ with the same spectrum are related according to $H' = O H O^{\trp}$ for some $O \in \Orth{N}$.  
Thus,
\begin{equation}
    \label{eq:R=O(N)}
    \TRev^2 = + \ident \quad \implies \quad \mathsf{R} = \Orth{N} \, ,~
\end{equation}
acting on $\Hilbert = \Comps^N$. 
Hence, a \textT-even Hamiltonian satisfying \eqref{eq:H=Hstar} is specified by its $N$ the eigenvalues $E_i \in \Reals$ and the diagonalizing orthogonal matrix $O \in \Orth{N}$.

\subsubsection{Ensembles for \texorpdfstring{$\TRev^2 = -\ident$}{-1 case}}
\label{sec:ensembles for -1}

We next consider the case $\TRev^2 = U U^* = -\ident$. In this scenario, $U^{\dagger} = -U^*$, and so $U = -U^{\trp}$ is \emph{antisymmetric}. 
By definition, $\det (U^{\trp}) = \det (U)$, while antisymmetry of $U$ implies that $\det (U^{\trp}) = \det (-U) = (-1)^{N} \det (U)$, meaning that $\det(U) = (-1)^N \det (U)$. Because $U$ is unitary, it is nonsingular (i.e., $\det (U) \neq 0$); thus, antisymmetry of $U$ is only possible if the dimension $N$ of the Hilbert space $\Hilbert$ is \emph{even}. 

The eigenvalue equation for $H$ is $H \ket{\psi_i} = E_i \ket{\psi_i}$; applying $\TRev$ from the left leads to $\TRev H \TRev^\dagger \TRev \ket{\psi_i} = E_i \TRev \ket{\psi_i}$, meaning that both $\ket{\psi_i}$ and $\TRev \ket{\psi_i}$ are eigenstates of $H$ with eigenvalue $E_i$. 
In the case $\TRev^2 = + \ident$, it is common for the states $\ket{\psi_i}$ and $\TRev \ket{\psi_i}$ to be equal, up to a phase. 
However, when $\TRev^2 = - \ident$, the states $\ket{\psi_i}$ and $\TRev \ket{\psi_i}$ are necessarily orthogonal. 
To see this, consider the inner product $\inprod{\phi}{\varphi} = \inprod{\TRev \varphi}{\TRev \phi}$; substituting $\ket{\phi} = \ket{\psi_i}$ and $\ket{\varphi} = \TRev \ket{\psi_i}$, we find that
\begin{align}
    \inprod{\psi_i}{\TRev \psi_i} &= \inprod{\TRev^2 \psi_i}{\TRev \psi_i} = - \inprod{\psi_i}{\TRev \psi_i} \, ,~~
\end{align}
meaning that the states $\ket{\psi_i}$ and $\TRev \ket{\psi_i}$ are orthogonal.

Thus, the Hamiltonian $H$ has twofold \emph{Kramers' degeneracy}~\cite{Wigner_Trev}: 
Every eigenstate $\ket{\psi_i}$ with energy $E_i$ has a partner $\TRev \ket{\psi_i}$ with energy $E_i$, for $1 \leq i \leq N$. 
We decompose the $2N$-dimensional Hilbert space into the basis of Kramers' pairs $\Hilbert = \operatorname{span} \smash{\{\ket{i}, \TRev\ket{i}\}_{i=1}^N}$. 
The analog of the Takagi decomposition for an antisymmetric unitary is $U$ is $U = V J V^{\trp}$ for some $V \in \Unitary{2N}$~\cite{Horn_Johnson_1985}; in the basis set by $V$~\eqref{eq:new T Ortho}, $\TRev = U K$ becomes
\begin{equation}
\label{eq:T with J}
    \TRev = J K ~~,~~~ J \coloneqq \bigoplus_{i=1}^{N} \begin{pmatrix}
        0 & 1 \\ 
        -1 & 0
    \end{pmatrix}\, , ~~
\end{equation}
where the $i$th $2 \times 2$ block of $J$ acts on the pair $\ket{i}$ and $\TRev \ket{i}$, ensuring that $\TRev^2 = - \ident$. The Hamiltonian $H$ is \textT even if
\begin{equation}
\label{eq:H=JHJ}
    \TChan (H) = J^{-1} H^* J = H \, .~~
\end{equation}
In this case, any change of basis $S \in \Unitary{2N}$ must preserve both the spectrum of $H$ and the form of $\TRev$~\eqref{eq:T with J}, which requires that $S^{\trp} J S = J$ -- i.e., $S$ is an element of the (unitary) \emph{symplectic group}, $S \in \Symp{N}$. 
Moreover, any two \textT-even Hamiltonians $H$ and $H'$ with the same spectrum are related according to $H' = S H S^{\dagger}$ for some $S \in \Symp{N}$. As a result,
\begin{align}
    \label{eq:R = Sp(2N)}
    \TRev^2 = - \ident \quad \implies \quad \mathsf{R} = \Symp{N} \, ,~~
\end{align}
acting on $\Hilbert = \Comps^{2N}$. 
Hence, a \textT-even Hamiltonian satisfying \eqref{eq:H=JHJ} is specified by its $N$ twofold-degenerate eigenvalues and its diagonalizing unitary symplectic matrix $S \in \Symp{N}$.

\subsubsection{Ensembles for \texorpdfstring{$\TRev^2 = -\ident$}{-1 case} with an additional symmetry}
\label{sec:ensembles for -1 with sym}

We note that further restrictions may be warranted when $\TRev^2 = -\ident$ and the Hamiltonian $H$ has an additional $\Ints_2$ symmetry~\cite{HaakeChaos}.
In particular, suppose that $H$ is \textT even \eqref{eq:H=JHJ} and there exists a $\Ints_2$ symmetry generator $Q$ satisfying $[H,Q]=[Q,\TRev]=0$ and $Q^2 = -\ident$ (e.g., parity or charge conjugation). 
In this case, $H$ may be decomposed as $H = H_+ \oplus H_-$, where the two $N \times N$ blocks act on the $\pm$ sectors of $Q$, respectively, $H^{\,}_+ = H^{*}_{-} = H_{-}^{\trp}$ (so that $H_{\pm}$ have the same $N$ eigenvalues), and $\TRev$ also exchanges the $\pm$ eigenstates of $Q$. 
Here, the allowed changes of basis $S$ are of the form $U \oplus U$, for arbitrary unitaries $U \in \Unitary{N}$. 
In other cases (e.g., in the presence of two mutually anticommuting $\Ints_2$ symmetries $Q$ and $Q'$), the allowed changes of basis may be restricted to $S = O \oplus O$ for $O \in \Orth{N}$. 

In all cases, the rotation group $\mathsf{R}$ is a subset of $\Symp{N}$. 
That group may correspond to a unitary ensemble, in which case $S = U \oplus U$ for $U \in \Unitary{N}$, or an orthogonal ensemble, in which case $S = O \oplus O$ for $O \in \Orth{N}$. 
In these cases, the rotation group  $\mathsf{R}$ is denoted $\Unitary{N}^{\otimes 2}$ or $\Orth{N}^{\otimes 2}$, respectively. 
In the former case, averages may be evaluated as described in Ref.~\citenum{GUEChannels} (see also Ref.~\citenum{notebook}), while in the latter case, the averages are evaluated as described in Sec.~\ref{sec:orthogonal_dynamics} (see also Ref.~\citenum{notebook2}).

\subsection{Averaging over Ensembles}
\label{sec:averaging}

Consider the evolution of an operator $A$ in the Heisenberg picture under a noisy, \textT-even Hamiltonian $H$ -- i.e.,
\begin{equation}\label{eq:HeisenbergInstance}
    A_H(t) = U_H^\dagger (t) A U^{\vpd}_H(t) = \ee^{\ii H t} A \ee^{-\ii H t},
\end{equation}
where the evolution of density matrices $\rho$ in the Schr\"odinger picture is captured by replacing $A \to \rho$ and $t \to - t$. 

While every \emph{instance} of $H$ leads to a realization of the noisy evolution, it is often useful to make statements about the \emph{average} evolution by averaging over an ensemble $\mathcal{E}$ of statistically similar Hamiltonians $H$, which results in a quantum channel. 
By performing an average, one characterizes the \emph{universal} features of the noisy ensemble, while a particular instance of the noise may not be representative of what happens over many experimental shots.
However, when the average over $H \in \mathcal{E}$ of expressions like $A_H(t)$ are large compared to higher cumulants, the average is also representative of a \emph{typical} instance of the noise. 
We use the machinery of RMT to evaluate higher moments of $A_H(t)$ analytically for \textT-even ensembles $\mathcal{E}$, focusing on the mean and variance of the noisy evolution~\eqref{eq:HeisenbergInstance}.

The quantities of interest can be viewed as functions $F(H)$ integrated over $H \in \mathcal{E}$ subject to the PDF $P_{\mathcal{E}}(H)$, of which $A_H(t)$~\eqref{eq:HeisenbergInstance} is an important example. 
The functions of interest typically involve products with deterministic matrices, such as observables or density matrices of interest, which we denote by $\{A_i\}$. 
Then, the average of $F(H;\{A_i\})$ takes the form
\begin{align}
\label{eq:F of H}
    \expec_{\mathcal{E}} \left[F(H, \{A_i\})\right] 
    =
    \int \thed H \, P_{\mathcal{E}} (H) \, F(H, \{A_i\})\, .
\end{align}

\subsubsection{Rotation invariance}
\label{sec:rotation-invariant average}

The key simplification that facilitates calculations is the invariance of the PDF $P_\mathcal{E}(H)$ under conjugation of $H$ by elements of the group $\mathsf{R}$. 
Moreover, given a Hamiltonian $H$ with a set of eigenvalues $\bvec{\lambda} = \operatorname{spec}(H)$, the set of all Hamiltonians with eigenvalues $\bvec{\lambda}$ are generated via 
$H' = V H V^\dagger$ for $V \in \mathsf{R}$, including the diagonal Hamiltonian $H_\text{diag} = \operatorname{diag}(\bvec{\lambda})$. 
Hence, $P_\mathcal{E}(H) = P_\mathcal{E}(\bvec{\lambda})$ depends only on the spectrum of $H$. 
Moreover, invariance of $P_\mathcal{E}(H)$ under conjugation by elements of $\mathsf{R}$ guarantees the following change of variables~\cite{MehtaRMT,GUEChannels}:
\begin{equation}\label{eq:measureDecomp}
    P_\mathcal{E}(H)\thed{} H = \rho(\bvec{\lambda}) p(V) \thed \bvec{\lambda} \thed V \, , ~
\end{equation}
where $\bvec{\lambda} \in \Reals^{N}$ specifies the $N$ eigenvalues of $H$ and $V \in \mathsf{R}$ is the (unitary) matrix of eigenvectors of $H$. 
This change of variables allows for independent integration (averaging) over the eigenvalues and eigenvectors of the random matrix $H$. As the matrix distribution $P_\mathcal{E}(H)$ only affects in the spectral part, the eigenvector probability is uniquely determined by the rotation invariance, which we discuss next.

Rotation invariance under $\mathsf{R}$ implies that that the eigenvector PDF $p(V)$ is the uniform/Haar distribution~\cite{GUEChannels, Simon_1995, Collins_2003, Collins_2006, Collins_2009, Collins_2021} over the matrix group $\mathsf{R}$. 
To see this, we observe that, for any $U \in \mathsf{R}$, the map $H \mapsto H' \equiv U H U^\dagger$ preserves the spectrum of $H$ while changing the matrix of eigenvectors according to $V \mapsto U V$. 
Moreover, the Jacobian for this change of variables is unity -- i.e., $\thed(UV) = \thed V$. 
Thus, the requirement that $P_{\mathcal{E}}(U H U^\dagger) = P_{\mathcal{E}}(H)$ implies that $p(UV) = p(V)$ for all $U \in \mathsf{R}$ -- i.e., $p(V)\thed V$ is a left-invariant measure over $\mathsf{R}$. 
Because $\mathsf{R}$ is also compact (and hence unimodular) in all of the cases of interest (see Sec.~\ref{sec:T ensembles}), the left- and right-invariant measures are equivalent to each other, and uniquely given by the uniform measure on $\mathsf{R}$~\cite{Simon_1995}. Uniformity implies that $p(V) \propto 1$, whose normalization constant we absorb into the integration measure $\thed V$ for brevity.

\subsubsection{Eigenvector integrals for \texorpdfstring{$k$-fold}{k-fold} channels}
\label{sec:k-fold eigenvector}

We first consider the integral over the matrix $V$ of eigenvectors of the random Hamiltonian $H$, which may be complicated for a generic function $F$~\eqref{eq:F of H}. 
However, these integrals simplify when one considers the evolution of $k$ copies of an observable $A$, which we call the \emph{$k$-fold channel},
\begin{equation}\label{eq:kfoldChannel}
    \varphi^{(k)}_{\mathcal{E}} (A,t) \equiv \expec_{\mathcal{E}} \left[ A_H (t)^{\otimes k} \right] \, ,
\end{equation}
which can be used to compute the $k$th moment of the average evolution $A_H(t)$~\eqref{eq:HeisenbergInstance}. 
One can also define the $k$-fold channel with different operators $\{A_i\}$ on each of the $k$ copies, which we denote $\varphi^{(k)}(\{A_i\}, t)$;
however, such cocumulants are unnecessary for the evaluation of moments of $A_H(t)$. 
Of particular interest are the first two moments of $A_H(t)$~\eqref{eq:HeisenbergInstance}. 
First, we consider the \emph{average}, given by the quantum channel
\begin{equation}\label{eq:k=1mom}
    \operatorname{avg}
    (A,t) \coloneqq \varphi^{(1)}_{\mathcal{E}} (A,t) = \int \intd{H} P_{\mathcal{E}} (H) \, \ee^{\ii H t} A \ee^{-\ii H t}\, .
\end{equation}
Second, we consider the \emph{variance}, given by
\begin{equation}\label{eq:k=2cum}
    \operatorname{var}
    (A,t) \coloneqq \varphi^{(2)}_{\mathcal{E}} (A,t) - \varphi^{(1)}_{\mathcal{E}} (A,t)^{\otimes 2} \, .~~
\end{equation}
To leverage the decomposition of the probability density~\eqref{eq:measureDecomp}, we diagonalize the Hamiltonian $H$ according to $H = V D V^\dagger$ for some $V \in \mathsf{R}$ and $D = \operatorname{diag}(\bvec{\lambda})$. 
For $k=1$, this leads to
\begin{equation}
    \varphi^{(1)}_{\mathcal{E}} (A,t) = \int  \intd{\bvec{\lambda}}\rho(\bvec\lambda) \intd{V} V\ee^{\ii D t}V^\dagger A V\ee^{-\ii D t}V^\dagger\, .
\end{equation}
More generally, the $k$-fold channel can be written
\begin{equation}
    \varphi^{(k)}_{\mathcal{E}} (A,t) = \int \intd{\bvec{\lambda}}\rho(\bvec\lambda) \, \intd{V}[V\ee^{\ii D t}V^\dagger A V\ee^{-\ii D t}V^\dagger]^{\otimes k}\, ,
\end{equation}
which involves $2k$ copies of each $V$ and $V^\dagger$. 
The operator content of $\varphi^{(k)}_{\mathcal{E}} (A,t)$ is obtained by contracting indices of
\begin{equation}
\label{eq:Haar projector}
    P_{\hspace{-0.7mm} m} \coloneqq \int_\mathsf{R} \intd{V} ( V \otimes V^\dagger)^{\otimes m}\, ,
\end{equation}
for $m = 2k$. 
Expressions of this form are known as Haar integrals, and their properties are determined entirely by the representations of the rotation group $\mathsf{R}$~\cite{Collins_2006, Collins_2021}. 

The key property of $P_{\hspace{-0.7mm} m}$ is that it projects onto tensor invariants of the group representation of $\mathsf{R}$. 
Each element $r \in \mathsf{R}$ has the unitary representation $V_r$ acting on vectors in $\Hilbert = \Comps^N$. 
The action of $r \in \mathsf{R}$ on an $m$-index tensor $T$ corresponds to contracting the $m$ legs of $T$ with $m$ copies of $V_r$ or its conjugate. 
The invariant tensors are those that are unmodified by contraction with $m$ copies of $V_r$ for every $r \in \mathsf{R}$.

The groups $\mathsf{R}$ relevant to time-reversal symmetry are the orthogonal group $\Orth{N}$ and the symplectic group $\Symp{N}$, both of which have a single invariant two-index tensor (e.g., an operator on $\Hilbert$).  
The only invariant two-index tensors for  $\mathsf{R} = \Orth{N}$ and $\mathsf{R} = \Symp{N}$ are the identity operator $\kron{ab}$ and the antisymmetric unitary tensor $J_{ab}$~\eqref{eq:T with J}, respectively. 
Considering four-index tensors, we find that the SWAP operator -- which acts as  $\operatorname{SWAP} \ket{a} \otimes \ket{b} = \ket{b} \otimes \ket{a}$  on $\ket{a} \otimes \ket{b} \in \Hilbert^{\otimes 2}$ -- is an invariant tensor for both $\Orth{N}$ and $\Symp{N}$, because it is unchanged under $(V \otimes V^\dagger)^{\otimes 2}$. 
For general $k$-fold channels, we consider operators on $\Hilbert^{\otimes m}$, where there exist other invariant tensors related to swaps and/or contracting indices corresponding to different copies of $\Hilbert$. 
The combinatorial coefficient that multiplies each contraction is given by the Weingarten functions on $\mathsf{R}$, which are denoted $\operatorname{Wg}^\mathsf{R}$~\cite{Collins_2006,Collins_2009, Collins_2021}. 
The details of the average over the matrix $V$ of eigenvectors strongly depend on the group of interest; we present the relevant equations for the $\Orth{N}$ in Sec.~\ref{subsec:orth_noisy_avg} and for $\Symp{N}$ in Sec.~\ref{subsec:symplectic_noisy_avg}. 

Finally, we comment that, if one considers discrete symmetries beyond \textT, additional choices of $\mathsf{R}$ beyond the classical matrix groups $\Unitary{N}$, $\Orth{N}$, and $\Symp{N}$ may be realized. 
This occurs in the presence of unitary, mutually \emph{anti}commuting symmetries, such as combinations of \textT, charge conjugation, and a chiral (or sublattice) symmetry. 
These three symmetries lead to a tenfold classification corresponding to the Altland-Zirnbauer ensembles~\cite{AZensembles}, for which the space of eigenvectors $\mathsf{R}$ is a \emph{symmetric} space instead of a classical matrix group. 
The toolbox we develop applies to these ensembles as well.

\subsubsection{Eigenvalues}
\label{sec:eigenvalue averages}

For the eigenvalue distribution $\bvec{\lambda}$, we note that $\rho(\bvec{\lambda}) \neq P_\mathcal{E}(\bvec{\lambda})$, due to a nontrivial Jacobian
. 
Instead, we find that
\begin{equation}
    \label{eq:spectral PDF}
    \rho(\bvec{\lambda}) = \abs{\Delta (\bvec{\lambda})}^{\beta} \, P_{\mathcal{E}} ( \operatorname{diag}(\bvec{\lambda})) \, ,~~
\end{equation}
where $\beta$ counts the number of real numbers needed to describe each element of the matrix $H$~\cite{eynardRMT} with $N$ unique eigenvalues, and is independent of $P_{\mathcal{E}}$.
For the three classical random-matrix ensembles~\cite{MehtaRMT, eynardRMT, Wigner_Trev} -- corresponding to the orthogonal, unitary, and symplectic groups -- the values are $\beta = 1$, $2$, and $4$, respectively. 
The Jacobian depends on the Vandermonde determinant $\Delta(\bvec{\lambda}) \coloneqq \prod_{i<j}(\lambda_i -\lambda_j)$~\cite{GUEChannels, MehtaRMT, eynardRMT}, which is the part of $\rho(\bvec{\lambda})$ responsible for the \emph{level repulsion} that is a hallmark of many-body quantum chaos~\cite{BohigasChaos, U1FRUC, CDLC1, ShenkerRMT, YoshidaCBD, YoshidaSFF, MehtaRMT, ConstrainedRUC, AmitQuantErgo, RMT_SFF, MIPT}.

Integrals over the eigenvalues $\bvec{\lambda}$ are taken with respect to the PDF $\rho(\bvec{\lambda})$~\eqref{eq:spectral PDF}, 
where one may choose any valid probability distribution $P_\mathcal{E}(\bvec{\lambda})$. 
For concreteness, we focus on Gaussian ensembles, which have the joint eigenvalue PDF $\rho (\bvec{\lambda})$
\begin{equation}
    \label{eq:GaussianSpectralDensity}
    \rho_\beta (\bvec{\lambda}) = \frac{1}{\Omega} \, \ee^{-\beta \sum_{n=1}^{N}\, \lambda^2_n /2 } \, \prod\limits_{i<j} \, \abs{\lambda_i - \lambda_j}^\beta \, ,~~
\end{equation}
where $\Omega$ is a normalization constant and we have written the Vandermonde determinant explicitly. We note that the same PDF can also be extended to  $\beta \in \Reals_+$~\cite{Dumitriu_2002}; however, these cases do not realize classical RMT ensembles~\cite{log_gases_forester}. 
One may also define non-Gaussian spectral PDFs $\rho_{\mathcal{E}} (\bvec{\lambda})$ for each of the classical matrix groups $\mathsf{R} = \Orth{N}$, $\Unitary{N}$, and $\Symp{N}$. In all cases, the eigenvector integrals remain the same.

Given a rotation group $\mathsf{R}$ under which $P_{\mathcal{E}}(H)$~\eqref{eq:measureDecomp} is invariant, we choose $\rho_{\beta} (\bvec{\lambda})$ to be the Gaussian ensemble associated with $\mathsf{R}$ for several reasons. 
The first is for concreteness and analytic tractability. 
The second is that the three Gaussian ensembles are the \emph{unique} ensembles that are both invariant under $\Unitary{N}$, $\Orth{N}$, and $\Symp{N}$ and have independent and identically distributed (i.i.d.) matrix elements. 
While other RMT ensembles exist that are invariant under $\mathsf{R}$, there may be a distinguished basis in which the distribution of matrix elements factorizes, making the ensembles less general and undermining the very goal of considering $\mathsf{R}$-invariant ensembles.
The third is that Gaussian ensembles are \emph{universal}, in the sense that the spectral properties of generic  $\mathsf{R}$-invariant  ensembles converge to those of the corresponding Gaussian ensemble as $N \to \infty$, up to mild conditions on the moments of matrix entries~\cite{TaoVu}.
Thus, the Gaussian ensembles are universal in the sense that their spectral properties persist at all $N$, while other ensembles only diverge from Gaussian ensembles at small $N$.

In evaluating various moments of $A_H(t)$~\eqref{eq:HeisenbergInstance} -- i.e., the $k$-fold channels $\varphi^{(k)}_{\mathcal{E}} (\{A_i\},t)$~\eqref{eq:kfoldChannel} -- the integral over the matrix $V$ of eigenvectors results in contractions between the operators $A_i$ and the matrices $\ee^{\pm \ii D t}$, where $D = \operatorname{diag}(\bvec{\lambda})$. 
Computing the average channel $\operatorname{avg}(A,t) = \varphi^{(1)}_{\mathcal{E}}(A,t)$ leads to an expression involving the two-point spectral form factor (SFF) $\mathcal{R}_2(t)$, which is the Fourier transforms of the two-point eigenvalue correlation function evaluated with respect to $\rho_{\beta} (\bvec{\lambda})$~\cite{BohigasChaos, guhr1998random, MehtaRMT,  Vinayak_2012, ShenkerRMT, YoshidaSFF, CDLC1, U1FRUC, ConstrainedRUC, MIPT, RMT_SFF, YoshidaCBD, delCampoGUESFF, Okuyama_2019, BrezinRMT, AmitQuantErgo}. 
Similarly, computing the $k$th moment $\varphi^{(k)}_{\mathcal{E}} (\{A_i\},t)$ leads to expressions involving higher-point SFFs, including $\mathcal{R}_{2k}(t)$ and $\mathcal{R}_{2k, \ell}(t)$ for various $\ell \leq \floor{k/2}$~\cite{GUEChannels, YoshidaSFF}. 

\section{Random Orthogonal Dynamics}
\label{sec:orthogonal_dynamics}

Here we derive exact results for \textT-even dynamics with orthogonal invariance. Most commonly, these are systems for which $\TRev^2 = + \ident$, for which the time-evolution operator is generated by Hamiltonians drawn from an ensemble of real-symmetric matrices. Less commonly, these results also apply to \textT-even dynamics with $\TRev^2 = - \ident$ but other symmetries restrict the invariant group, such as the aforementioned case when two anticommuting $\mathds{Z}_2$ symmetries are present. 
For simplicity, we explicitly consider noisy time evolution generated by a Hamiltonian $G$ drawn from the Gaussian Orthogonal Ensemble (GOE), and we derive exact results for the average unitary evolution of states and operators and the variance, and outline how to compute higher moments. 
\subsection{Average of the noisy channel}
\label{subsec:orth_noisy_avg}
We first compute the average of $A_H(t)$~\eqref{eq:HeisenbergInstance} over a rotation-invariant ensemble $\mathcal{E}$. 
Similar analyses have been performed for $\Unitary{N}$~\cite{GUEChannels,Vinayak_2012}, and an analysis for $\Symp{N}$ appears in Sec.~\ref{sec:symplectic_dynamics}. 
Starting from $\operatorname{avg}(A,t)$~\eqref{eq:k=1mom}, we rewrite the integral in terms of eigenvalues and eigenvectors, resulting in the channel
\begin{align}\label{eq:preaveraged_Onefold}
    \varphi^{(1)}_{\mathcal{E}} (A,t) 
    = \notag 
    & \int \intd{\lambda} \rho^{\,}_{\beta} (\lambda) \, \ee^{\ii (\lambda_m-\lambda_n) t} \times \\
    & \int_{\Orth{N}} \intd{\mu(V)} V \ketbra{m}{m} V^\trp A V \ketbra{n}{n} V^\trp \, ,
\end{align}
where $V^\dagger = V^\trp$ because $\mathsf{R} = \Orth{N}$.

We work in the basis in which $\TRev = K$~\eqref{eq:new T Ortho}, and define the symmetric and
antisymmetric parts of an operator $A$ as 
\begin{equation}
\label{eq:orth e/o}
    A^{\text{O}}_\text{e} \coloneqq \frac{A+A^\trp}{2} \, , \; A^{\text{O}}_\text{o} \coloneqq \frac{A-A^\trp}{2} \, .
\end{equation}
Next, we use rotation invariance to calculate the integral over the matrix $V$ of eigenvectors, following Ref.~\citenum{Collins_2006}. 
The remaining integrals over the eigenvalues $\bvec{\lambda}$ result either in constants or the two-point spectral form factor (SFF) for the orthogonal-invariant ensemble $\mathcal{E}$. 
The average channel takes the form
\begin{equation}\label{eq:OrthAvgChannel}
    \varphi^{(1)}_{\text{O}} (A,t)  = (1-h_{\text{O}}(t)) A^{\text{O}}_{\text{e}} + g_{\text{O}}(t)A^{\text{O}}_{\text{o}} + h_{\text{O}}(t) \frac{\tr A}{N} \ident\,,
\end{equation}
which contains new terms involving $A^{\trp}$ compared to, e.g., the depolarizing channel that recovers when $\mathsf{R}=\Unitary{N}$~\cite{GUEChannels}. 
The time-dependent amplitudes are defined as
\begin{equation}\label{eq:amplitudesOrthChannel}
        g_{\text{O}} (t) = \frac{ \mathcal{R}^{\text{O}}_2(t)-N}{N(N-1) } ,\quad 
        h_{\text{O}} (t) = \frac{ N^2-\mathcal{R}^{\text{O}}_2(t)}{(N+2)(N-1)}
        \, 
\end{equation}
in terms of the two-point spectral form factor
\begin{equation}\label{eq:twoPointSFFDef}
    \mathcal{R}^{\text{O}}_2(t) \coloneqq \expec_\text{GOE} \sum_{i,j=1}^{N} \exp(\ii (\lambda_i-\lambda_j)t)\, ,
\end{equation}
for $\mathsf{R}= \Orth{N}$, where $\{\lambda_i\}$ are the eigenvalues of the random Hamiltonian $H$. 
By construction, the SFF $\mathcal{R}_2(t)$ is an even function of $t$, as are $g(t)$ and $h(t)$ \eqref{eq:amplitudesOrthChannel}. 
As a result, the average channel~\eqref{eq:OrthAvgChannel} captures both the average Heisenberg evolution of operators and the Schr\"odinger evolution of density matrices. 
We also stress that, in contrast to unitary ensembles with $\mathsf{R} = \Unitary{N}$~\cite{GUEChannels}, the average channel~\eqref{eq:OrthAvgChannel} is \emph{basis dependent}, as it involves the transpose, which is not invariant under general changes of basis. 
However, the preferred basis in this case is determined by the choice $\TRev = K$ (when multiple such bases exist, any are valid). 
Essentially, time-reversal symmetry fixes a basis in which the Hamiltonian $H$ is real valued. 

Further progress requires specifying the spectral PDF $\rho^{\,}_1 (\bvec{\lambda})$~\eqref{eq:spectral PDF}, which fully determines the SFF $\mathcal{R}^{\text{O}}_2(t)$~\eqref{eq:twoPointSFFDef}. 
Evaluating the SFF and other integrals with respect to the spectral PDF are facilitated via decompositions in a basis of orthogonal polynomials. 
Many common choices of $\rho^{\,}_{1} (\bvec{\lambda})$~\eqref{eq:spectral PDF} lead to a natural basis for both the Vandermonde determinant and functions of the spectrum, allowing for analytical or numerical evaluation. 
For Gaussian ensembles, the correct choice of orthogonal polynomials corresponds to the Hermite polynomials (which are orthogonal with respect to the Gaussian measure $\ee^{-\lambda^2} \thed \lambda$. 
In the specific case $\mathsf{R} = \Orth{N}$, the correct choice of polynomials corresponds to linear combinations of Hermite polynomials~\cite{MehtaRMT}. 
In Sec.~\ref{subsec:SFF 2}, we derive $\mathcal{R}_2(t) $~\eqref{eq:twoPointSFFDef} for the GOE for arbitrary Hilbert-space dimension $N$.

Using the SFF $\mathcal{R}^{\text{O}}_2(t)$ derived in Sec.~\ref{subsec:SFF 2} and plotted in Fig.~\ref{fig:GOESFF}, we make several observations about the average channel~\eqref{eq:OrthAvgChannel}.  
First, we note that $g_{\text{O}}(0)=1$ and $h_{\text{O}}(0)=0$, so that $\varphi^{(1)}_{\text{O}}(A,0)=A^{\text{O}}_{\text{e}} + A^{\text{O}}_{\text{o}} = A$. 
At very early times near the dip of the SFF -- where $\Order{1/N} \leq \mathcal{R}^{\text{O}}_2(t) \leq \Order{1}$ -- we find that $g_{\text{O}}(t) \approx -1/N$ and $h_{\text{O}}(t) \approx 1 - 1/N $, so that $\varphi^{(1)}_{\text{O}}(A,\epsilon) \approx (A^{\text{O}}_{\text{e}} - A^{\text{O}}_{\text{o}} + \tr (A) \ident)/N + \Order{N^{-2}} \approx (A^{\trp} + \tr (A) \ident)/N$. 
At late times $t \geq N$, the SFF plateaus to $\mathcal{R}^{\text{O}}_2(t) = N$, so that $g_{\text{O}}(t)=0$ and $h_{\text{O}}(t) \approx 1 - 2/N$, so that $\varphi^{(1)}_{\text{O}}(A,\epsilon) \approx ( A^{\text{O}}_{\text{e}} + \tr (A) \ident)/N$. 
In other words, at late times $t \gtrsim N$ -- or, equivalently, for large variance of the random Hamiltonian $H$ -- the average channel~\eqref{eq:OrthAvgChannel} annihilates the antisymmetric part of the operator $A$, which we view as the \textT-odd part of $A$. 
As in the case of the GUE~\cite{GUEChannels}, the Haar-random limit $\varphi^{(1)}_{\text{O}}(A,t) \propto \tr (A) \ident$ is never realized; the closest that the random Gaussian channel comes to this limit corresponds to the dip of the SFF (see Fig.~\ref{fig:GOESFF}).

\subsection{Typicality of the orthogonal channel}
\label{sec:GOE atyp}

\begin{figure*}[t]
    \centering
    \includegraphics[width=1\linewidth]{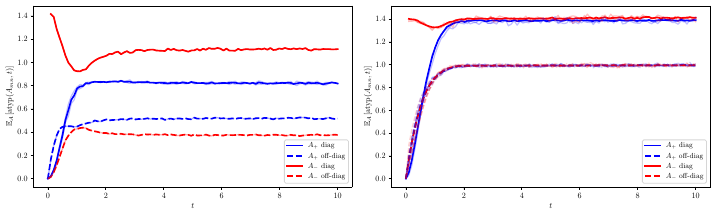}
    \caption{The atypicality of evolved matrix elements $\mathrm{atyp}(A^\pm_{mn}, t)$~\eqref{eq:atyp def} for the GOE, averaged over the operator $A$ and over diagonal (solid lines) and off-diagonal (dashed lines) matrix elements, for $N=2$ (left) and $N=16$ (right). We consider the atypicality of matrix elements of the symmetric ($+$, in blue) and antisymmetric ($-$, in red) components of the operator $A$ separately, as the average channel~\eqref{eq:OrthAvgChannel} acts differently on each. 
    For $N=16$, the transparent curves represent the atypicalities of particular matrix elements.  To set the scale for the $y$ axis, we note that a similar notion of atypicality for a Gaussian random variable is $\Order{1}$
    , which is consistent with sub-Gaussian tails for the distribution of matrix elements $A_{mn}(t)$ for all $t$.
    The atypicality of matrix elements increases with $t$
    , and the diagonal elements' saturating to $\sqrt{2}$ at late times. }
    \label{fig:GOE_atyp}
\end{figure*}

The channel $\varphi^{(1)}_{\mathcal{E}}(A,t)$~\eqref{eq:OrthAvgChannel} captures the average evolution of the operator $A$ under an ensemble of noisy Hamiltonians $H \in \mathcal{E}$. 
In certain scenarios, $\varphi^{(1)}_{\mathcal{E}}(A,t)$ also captures a \emph{typical} instance of the noisy evolution, such that averaging over a small number of experimental shots leads to behavior well captured by $\varphi^{(1)}_{\mathcal{E}}(A,t)$~\cite{GUEChannels}. 
We characterize how well the average channel captures a typical instance of the noise by comparing various moments of matrix elements of $A_H(t)$~\eqref{eq:HeisenbergInstance} -- such as the variance $\operatorname{var}(A,t)$~\eqref{eq:k=2cum} -- with $H$ sampled from $\mathcal{E}$. 

We construct the variance~\eqref{eq:k=2cum} from the second moment of $A_H(t)$~\eqref{eq:HeisenbergInstance} via the \emph{twofold} channel
\begin{equation}\label{eq:twofoldChannel}
    \varphi^{(2)}_{\mathcal{E}} (A,B,t) \coloneqq \hspace{-1.5mm}  \int \hspace{-0.7mm}  \intd{H} P_{\hspace{-0.6mm} \mathcal{E}} (H) \, \ee^{\ii H t} A \ee^{-\ii H t} \hspace{-0.6mm} \otimes \ee^{\ii H t} B \ee^{-\ii H t} ,
\end{equation}
which acts on the doubled Hilbert space $\smash{\mathcal{H}^{\otimes 2} = \Complex^N \otimes \Complex^N}$. 
The twofold channel $\varphi^{(2)}_{\mathcal{E}}$ facilitates the computation of numerous quantities related to noisy dynamics generated by $H \in \mathcal{E}$, including  correlation functions, purities, and the variance of matrix elements of $A_H(t)$~\eqref{eq:HeisenbergInstance}, which we use to assess typicality of the average channel  $\varphi^{(1)}_{\mathcal{E}}(A,t)$~\eqref{eq:OrthAvgChannel}.

The variance of matrix elements of $A_H(t)$~\eqref{eq:HeisenbergInstance} is given by
\begin{align}\label{eq:matelvar_GOE}
    &\var(A_{mn},t) \coloneqq \expval{ \abs{A_{mn} (t)}^2} - \abs{\expval{A_{mn}(t)}}^2 \\
    &= \matel*{mm}{\left(\varphi^{(2)}_{\mathcal{E}} (A, A^*,t) - \varphi^{(1)}_{\mathcal{E}} (A,t)^{\otimes 2}\right)}{nn} \notag 
\end{align}
which is the motivation for evaluating $\varphi^{(2)}_{\mathcal{E}}(A,B,t)$~\eqref{eq:twofoldChannel}.

Evaluating the $k$-fold channels $\varphi^{(k)}_{\mathcal{E}} (A_1,\dots,A_k,t)$~\eqref{eq:kfoldChannel} results in particularly unwieldy expressions for $k \geq 2$. 
For orthogonal ensembles with $\mathsf{R} = \Orth{N}$, such formulae are not appreciable even from a distance~\cite{YoshidaSFF}. 
Accordingly, we merely discuss the structure of the $k$-fold channel below, and provide further details necessary for both symbolic and numerical calculations in the accompanying \texttt{Mathematica} notebook~\cite{notebook2}.
The twofold channel $\varphi^{(k)}_{\mathcal{E}} (A,B,t)$~\eqref{eq:twofoldChannel} contains all unique operators acting on $\Hilbert^{\otimes 2}$ that can be formed by contracting the indices of the operators $A$ and $B$, their transposes, the identity (an invariant of $\Orth{N}$), and the SWAP operator. 
The resulting expression contains 99 distinct operators on $\Hilbert^{\otimes 2}$; although some simplifications arise when $B$ is related to $A$~\cite{notebook2}, the resulting expression remains too convoluted to be useful. 

Instead, we consider a notion of \emph{atypicality} of the matrix element $A_{mn} (t) = \matel*{m}{\ee^{\ii H t} A \ee^{-\ii H t}}{n}$, which is defined in terms of higher moments of the noisy channel according to 
\begin{equation}
\label{eq:atyp def}
    \mathrm{atyp}(A_{mn}, t) \coloneqq \sqrt{\frac{\mathbb{E}_{\mathcal{E}}\abs{A_{mn}(t)}^4}{\left(\mathbb{E}_{\mathcal{E}}\abs{A_{mn}(t)}^2\right)^2}-1} \in \Reals_+ \, ,
\end{equation}
where $\abs{A_{mn}(t)}^4$ and $\abs{A_{mn}(t)}^2$ are evaluated in terms of the fourfold and twofold channels $\varphi^{(4)}_{\mathcal{E}}$ and $\varphi^{(2)}_{\mathcal{E}}$, respectively, applied to combinations of $A$ and its complex conjugate $A^*$.  
As a result, $\mathrm{atyp}(A_{mn}, t)$ depends on the kurtosis of the distribution of $A_{mn}(t)$. 
In principle, one could instead compare the variance (or second moment) to the average, as in Ref.~\citenum{GUEChannels} for the GUE; however, the definition above remains useful even when the average of a matrix element vanishes, as is the case with antisymmetric operators at large $t$ under the GOE channel~\eqref{eq:OrthAvgChannel}. 

A plot of the atypicality $\mathrm{atyp}(A_{mn}, t)$~\eqref{eq:atyp def} appears in Fig.~\ref{fig:GOE_atyp} for $N=2$ and $N=16$. 
To simplify presentation, we average over ensembles of symmetric and antisymmetric operators $A_{\pm}$, which are drawn according to
\begin{equation}
\label{eq:A_pm for atyp}
    A_{\pm}= \frac{1}{2}(A \pm A^\trp)\, , \quad A \sim \mathrm{GUE}(0, 1/N)\, ,
\end{equation}
so that $A_+$ is drawn from the GOE, and we also average over the diagonal and off-diagonal matrix elements separately. 
We note that most matrix elements have vanishing atypicality at $t=0$, since no randomness has been introduced by noisy evolution; however, matrix elements that are identically zero at $t=0$ -- such as the diagonal elements of $A_-$ -- acquire a nonzero atypicality in the limit $t \to 0^+$, due to cancellations in the $t$-dependent linear terms in the Taylor series of $\abs{A_{mn}}^4/\abs{A_{mn}^2}^2$. 
The atypicality of nonzero matrix elements grows as a function of $t$, saturating to an $\Order{1}$ value at a time corresponding to the dip in the SFF (see Fig.~\ref{fig:GOESFF}) and the maximum value $h_\text{O}(t)$~\eqref{eq:amplitudesOrthChannel}. 

Regarding the plots in Fig.~\ref{fig:GOE_atyp}, we make several observations. 
Although the moments test used to diagnose (a)typicality differs from that used for the GUE~\cite{GUEChannels}, we observe qualitatively similar behavior. 
We note that generic matrix elements (those that are not identically zero at $t=0$) exhibit typicality for small $t$ (or, equivalently, small channel variance), as with the GUE. 
In the low-noise regime, the average channel~\eqref{eq:OrthAvgChannel} captures a \emph{typical} instances of the noisy evolution.
We also note that the atypicality of matrix elements saturates to a finite, $\Order{1}$ value of roughly $\sqrt{2}$ for arbitrarily large $N$, meaning that the atypicality of the average channel is bounded, as in the GUE case. 
Moreover, the atypicality gives a na\"ive suggestion that the tails of the GOE distribution decay faster than a Gaussian with unit variance (up to the fourth moment), which indicates  exponential concentration about the mean~\cite{Vershynin_high_dim}. Indeed, such concentration is expected for the simple random-matrix ensembles we consider herein. 

\subsection{Spectral form factors}
\label{subsec:SFF 2}

All dependence of the average channel $\varphi^{(1)}_{\text{O}} (A,t)$~\eqref{eq:OrthAvgChannel} on the GOE spectral PDF $\rho^{\,}_1 (\bvec{\lambda})$~\eqref{eq:spectral PDF} and the duration $t$ is captured by the two-point SFF $\mathcal{R}^{\text{O}}_2(t)$~\eqref{eq:twoPointSFFDef}, which we write as
\begin{equation}
    \mathcal{R}^{\text{O}}_2(t) = N +  \expec_{\text{GOE}}\sum_{m\neq n} \ee^{\ii (\lambda_m-\lambda_n)t} \, . ~\label{eq:SFF nonrepeating}
\end{equation}
Because each term in the sum depends only on a pair of eigenvalues $\lambda_m$ and $\lambda_n$, the spectral average can be taken with respect to the two-eigenvalue marginal  distribution $\smash{\rho^{(2)}_1 (\lambda_m, \lambda_n)}$, which is the same for all pairs $m$ and $n$ due to invariance of the Gaussian spectral PDFs $\rho_{\beta} (\bvec{\lambda})$~\eqref{eq:GaussianSpectralDensity} under relabeling of the eigenvalues. 
Using these facts, we rewrite the SFF~\eqref{eq:SFF nonrepeating} as
\begin{align}
    \mathcal{R}^{\text{O}}_2(t) = N + N (N-1) \kappa^{\text{O}}_2 (t) \, ,~~ \label{eq:GOE SFF with kappa}
\end{align}
where we have implicitly defined the Fourier transform of the marginal eigenvalue PDF $\smash{\rho^{(2)}_1 (\lambda_1, \lambda_2)}$ via
\begin{align}
    \kappa^{\text{O}}_2 (t) &\coloneqq\frac{1}{N(N-1)} \expec_\text{GOE} \sum_{m \neq n} \ee^{\ii t (\lambda_m-\lambda_n) } \notag \\
    &\;=\int \hspace{-0.7mm} \thed \lambda_1 \thed \lambda_2 \,\rho_1^{(2)} (\lambda_1, \lambda_2)  \ \ee^{\ii (\lambda_1-\lambda_2) t}  \, ,~
    \label{eq:kappaO_2} 
\end{align}
where 
$\rho^{(2)}_1 ( \lambda_1 , \lambda_2)$ is obtained by integrating (i.e., marginalizing)  
$\rho^{\,}_1(\bvec{\lambda})$~\eqref{eq:GaussianSpectralDensity} over all but two of its arguments. 

The eigenvalue PDF $\smash{\rho^{\,}_{\beta} (\bvec{\lambda})}$~\eqref{eq:GaussianSpectralDensity} for any value of $\beta$ can be viewed as the Boltzmann weight for a gas of $N$ charged particles in two spatial dimensions interacting via Coulomb forces. 
Accordingly, $\rho^{\,}_{1} (\bvec{\lambda})$ can be viewed as the PDF associated with a determinental point process, which implies that the two-eigenvalue marginal PDF can be expressed via a determinant:
\begin{align}
    \hspace{-0.5mm} \rho^{(2)}_{1} (\lambda_1, \lambda_2) &= 
    \frac{ \det_{i,j=1,2} K(\lambda_i, \lambda_j) }{N(N-1)}
    \, .  ~\label{eq:2eig pdf}
\end{align}
The function $K$ is the (quaternionic) GOE kernel,
\begin{equation}
\label{eq:GOE_kernel}
    K(x,y) = \begin{pmatrix}
        \tilde S(x,y) & D(x,y)\\
        J(x,y) & \tilde S(y,x)
    \end{pmatrix}\; ,
\end{equation}
\noindent
expressed in terms of the functions $S, D, J$ and $\alpha$~\eqref{appeq:proxyFuncs}, which are derived in Ref.~\citenum{MehtaRMT}. 
Since the entries of the kernel $K(x,y)$ are quaternionic, their multiplication is noncommutative, and so the determinant above~\eqref{eq:2eig pdf} is defined in terms of the Pfaffian of a ``flattened'' quaternion matrix~\cite{MehtaRMT} (see App.~\ref{app:quaternionDet}).
It might be surprising that the form of the two-eigenvalue PDF is much more complicated for the GOE than the GUE, when the only distinction is that the members of the ensemble are real matrices with orthogonal invariance. From a mathematical perspective, their forms are much more complicated because one needs to choose skew-orthogonal polynomials (i.e., polynomials that are orthogonal with respect to a skew-symmetric inner product) to decompose the Vandermonde determinant properly. This is because antiunitarity of the time-reversal operator itself naturally leads to a skew-symmetric inner product~\cite{MehtaRMT}. 

Evaluating the determinant~\eqref{eq:2eig pdf} leads to
\begin{multline}
\label{eq:determinantGOE}
    \rho^{(2)}_1(\lambda_a, \lambda_b) =  \tilde S(\lambda_a,\lambda_a)\tilde S(\lambda_b,\lambda_b)-\tilde S(\lambda_a,\lambda_b)\tilde S(\lambda_b,\lambda_a )\\
    + D(\lambda_a,\lambda_b)J(\lambda_a,\lambda_b) 
\end{multline}
To evaluate $\kappa^{\text{O}}_2(t)$~\eqref{eq:kappaO_2}, we then take the Fourier transform of $\smash{\rho^{(2)}_1(\lambda_1, \lambda_2)}$. The various terms that appear can be decomposed onto a basis of orthogonal polynomials; for the Gaussian ensembles, the correct choice is given by

\begin{align}
    \label{eq:SHO functions}
    \varphi_n (x) = \inprod{x}{n} \coloneqq (\sqrt{\pi}2^n n!)^{-1/2}  \ee^{-x^2/2} H_n(x) \, ,~
\end{align}
where $H_n(x)$ is the $n$th (physicist's) Hermite polynomial 
and $\varphi_n(x)$ is the normalized eigenfunction of the Hamiltonian $H= (p^2 + x^2)/2$ with energy $E_n=n+1/2$. 

In terms of the functions $\varphi_n (x)$, the terms necessary to evaluate $\kappa^{\text{O}}_2(t)$~\eqref{eq:kappaO_2} starting from $\rho^{(2)}_1(\lambda_1, \lambda_2)$~\eqref{eq:determinantGOE} are 
\begin{subequations}\label{eq:FTsBlob}
    \begin{gather}
    \label{eq:kappaU_2}
    \kappa^{\text{U}}_2(t) \coloneqq \int\, \thed x\thed y\, \ee^{\ii(x-y)t}\rho^{(2)}_2(x,y) \; ,\\
    \label{eq:XFT}
    X_{m,n}(t) \coloneqq  \int\, \thed x\, \ee^{\ii xt} \varphi_m(x)\varphi_n(x) = \matel*{m}{\ee^{\ii t \hat{x}}}{n}\;
    ,\\
    \label{eq:YFT}
    Y_{m,n}(t) \coloneqq \int\, \thed x\, \ee^{\ii xt} \varphi_{m}(x) \int_{-\infty}^{\infty} \thed y\, \varepsilon(x-y) \varphi_n(y)\,,\\
    \label{eq:ZFT}
    Z_{m,n}(t) \coloneqq \int\, \thed x \thed y\, \ee^{\ii(x-y)t} \varepsilon(x-y)\varphi_m(x)\varphi_n(y) \; ,\\
    \label{eq:IFT}
    \mathcal{I}(t) \coloneqq \sum_{n=0}^{N-1}X_{n,n}(t)= e^{-t^2/4}L^1_{N-1}\left(-\frac{t^2}{2}\right)\;,
    \end{gather}
\end{subequations}
where $\varepsilon(x) = \operatorname{sign}(x)/2$ and $\kappa_2^U(t)$ is the analogue of $\kappa^{\text{O}}_2(t)$ for the GUE -- i.e., the Fourier transform of the two-eigenvalue marginal PDF $\rho^{\,}_2(\bvec{\lambda})$ for $\beta = 2$ and $\mathsf{R}=\Unitary{N}$. An analytic expression for $\kappa_2^U(t)$ appears in Ref.~\citenum{GUEChannels}. 

\begin{figure}[t]
    \centering
    \includegraphics[width=1\linewidth]{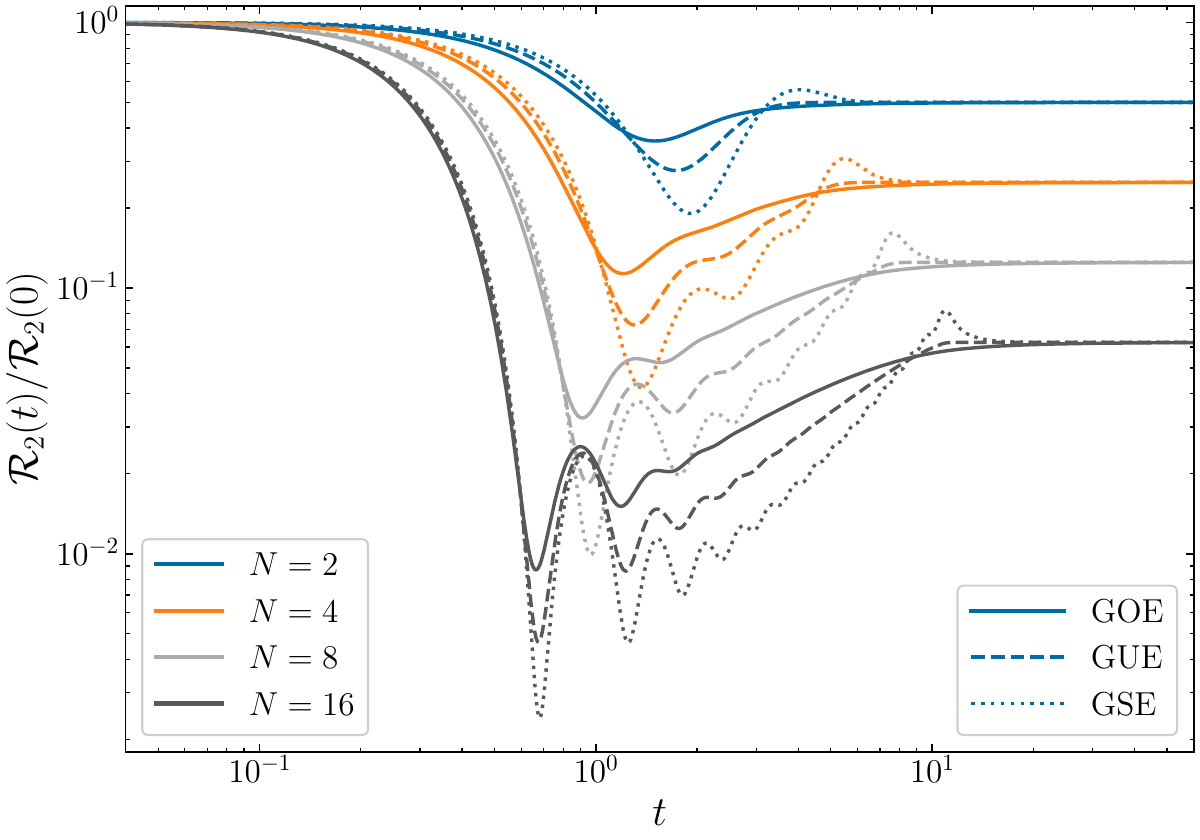}
    \caption{The normalized spectral form factor $\mathcal{R}_2(t)/\mathcal{R}_2(0)$~\eqref{eq:twoPointSFFDef} for the GOE (solid), the GUE (dashed), and the GSE (dotted) for various $N$. All three ensembles lead to the dip-ramp-plateau behavior that is a fingerprint of chaotic systems with level repulsion~\cite{YoshidaSFF}. The SFF for GOE exhibits the hallmark dip at an earlier time than does the SFF for GUE; and the GSE dip happens last. The difference between these become less distinguishable as $N \to \infty$. Additionally, the value of $\mathcal{R}_2(t)$ at the dip is smaller for GOE than for GUE; the GSE dips to even lower values. For GUE and GOE ensembles, $\mathcal{R}_2(t) \to N$ reaches a plateau after the Heisenberg time $t \gtrsim N$, while the ramp regime is suppressed due to small $N$. For GSE, it reaches $2N$, the factor of 2 being due to Kramers degeneracy~\cite{MehtaRMT}.}
    \label{fig:GOESFF}
\end{figure}
We now evaluate the Fourier transforms~\eqref{eq:FTsBlob}. First, we consider the term $X_{m,n}(t)$~\eqref{eq:XFT}, finding that
\begin{equation}\label{eq:expMatEl}
    \hspace{-2.7mm} X_{m,n}(t) = \ee^{\frac{
    -t^2}{4}} \hspace{-0.4mm} \begin{cases} \sqrt{\frac{n!}{m!}} 
    \left(\frac{\smash 
    \ii t}{\sqrt{2}}\right)^{m-n}
    L_n^{m-n}\left(-\frac{
    -t^2}{2}\right) & m \geq n \\
    \sqrt{\frac{m!}{n!}} 
    \left(\frac{\smash 
    \ii t}{\sqrt{2}}\right)^{n-m}
    L_m^{n-m} \left(-\frac{
    -t^2}{2}\right) & m \leq n
    \end{cases} \, , 
\end{equation}
where details of this derivation appear in Refs.~\citenum{GUEChannels} and \citenum{Okuyama_2019}. 
Details of how the other Fourier transforms~\eqref{eq:FTsBlob} are derived appear in App.~\ref{app:proxy}. The resulting expressions are
\begin{subequations}
    \begin{align}
        Z_{m,n} &= \frac{-i c_m c_n}{2\pi} \ii^{m+n}(-1)^n \left. \partial_\alpha^{m}\partial_\beta^n\,\xi(\alpha,\beta,t) \right|_{\alpha,\beta = 0}\;, \label{eq:Z_gf} \\
        Y_{m,n} &= \frac{-\ii c_m c_n}{2 \pi} \ii^{m+n}(-1)^n \left. \partial_\alpha^m \partial_\beta^n\, \Psi(\alpha, \beta, t) \right|_{\alpha, \beta  =0}\,, \label{eq:Y_gf}
    \end{align}
\end{subequations}
which make use of the constant  $c_m \coloneqq (\sqrt{\pi} \, 2^m \, m!)^{-1/2}$ -- the normalization constant for $\varphi_m(x)$ -- along with the generating functions $\Psi$ and $\xi$, which are given by
\begin{subequations}
\begin{align}
    \xi(\alpha, \beta, t) &\coloneqq -2\sqrt{\pi} \, \ee^{2\alpha\beta} \, F(t-(\alpha+\beta))\, , \label{eq:xi def} \\
    \Psi(\alpha, \beta, t) &\coloneqq \ee^{-t^2/4}\ee^{(\alpha - \beta) t} \xi(\alpha, \beta, t/2)\, , \label{eq:psi def} 
\end{align}
\end{subequations}
where $F$ is the Dawson function
\begin{equation}
    F(x) = \ee^{-x^2}\int_{\vspace{1mm}0}^x \thed y\,\ee^{y^2} = \frac{\sqrt{\pi}}{2}\, \ee^{-x^2} \, \text{erfi} (x) \, .
\end{equation}
We now compute $\kappa^{\text{O}}_2(t)$~\eqref{eq:kappaO_2} for even dimension $N$, in which case the function $\alpha$ in the GOE kernel $K(x,y)$~\eqref{eq:GOE_kernel} vanishes. 
Using the Fourier transforms defined above~\eqref{eq:FTsBlob},  we find that
\begin{widetext}
    \begin{align}
        \kappa_2^{\text{O}} (t) 
        = 
        \kappa^{\text{U}}_2(t)\,-& \sqrt{\frac{N}{2}}\Bigg[\mathcal{I}(t) Y_{N-1,N}(-t) + \mathcal{I}(-t) Y_{N-1,N}(t)-
        \sum_{j=0}^{N-1} X_{j,N-1}(-t)\; Y_{j,N}(t)
        - 
        \sum_{j=0}^{N-1}  X_{j,N-1}(t) Y_{j,N}(-t)
        \Bigg]\notag\\
         -&
        \sum_{j=0}^{N-1}
        \sqrt{\frac{j+1}{2} }
         \Bigg( Z_{j,j+1}(t)
         - Z_{j+1,j}(t) \Bigg) +
        \sum_{j,k=0}^{N-1} \left(\sqrt{\frac{j+1}{2} }Y_{j,k}(t)X_{k,j+1}(-t) - Y_{j+1,k}(t)X_{k,j}(-t)\right)\notag\\
        +&\sqrt\frac{N}{2}\sum_{j=0}^{N-1} \left( \sqrt{\frac{j+1}{2} }
        Y_{j,N-1}(t) Y_{j+1,N}(-t)  -Y_{j,N-1}(t) Y_{j-1,N}(-t)\right)
        \,.
        \label{eq:O kappa}
    \end{align}
\end{widetext}
Next, when $N$ is odd, $\alpha \neq 0$, and so we find that
\begin{align}
    \kappa_{2,\text{odd}}^{\text{O}} (t) &= \kappa_2^{\text{O}} (t) + \Delta_\alpha(t)
    + \Delta_u(t)
    \, .~
    \label{eq:O kappa odd N}
\end{align}
To define the functions $\Delta_{\alpha}(t)$ and $\Delta_{u}(t)$, we first define
\begin{equation}
    F_n(t) \coloneq \sqrt{2 \pi} \ii^n \varphi_n(x)\, ,
\end{equation}
and the normalization constant
\begin{equation}
\label{eq:A_N norm}
    A_N \coloneqq \int\limits_{-\infty}^\infty \thed x \varphi_{N-1}(x)\, .
\end{equation}
In terms of these functions, the new terms that contribute to $\kappa_{2,\text{odd}}^{\text{O}} (t)$~\eqref{eq:O kappa odd N} are given by
\begin{multline}
\Delta_{\alpha}(t)
\coloneqq
\frac{1}{A_N} \sum_{\pm} \Bigg[
F_{N-1}(\pm t)\Big(I(\mp t)+\sqrt\frac{N}{2}\,Y_{N-1,N}(\mp t)\Big)
\\
-\sqrt\frac{N}{2}\,Y_{N-1,N}(\pm t)\,F_{N-1}(\mp t)
-\sum_{j=0}^{N-1}X_{N-1,j}(\pm t)\,F_j(\mp t)
\Bigg]\,,
\end{multline}
for the first type and
\begin{multline}
\Delta_{u}(t)
\coloneqq
\frac{1}{A_N}\sum_{\pm} \sum_{j=0}^{N-1}\sqrt{\frac{j+1}{2}}
\\
\times \Big[
Y_{j,N-1}(\pm t)\,F_{j+1}(\mp t)
-F_j(\pm t)\,Y_{j+1,N-1}(\mp t)
\Big] \, ,~
\end{multline}
for the second. 

Having determined $\kappa_2^{\text{O}}(t)$, the SFF~\eqref{eq:GOE SFF with kappa} follows immediately. 
For comparison, in Fig.~\ref{fig:GOESFF}, we plot the two-point SFF $\mathcal{R}_2(t)$ for both the GOE and GUE, for several values of $N$. 
We comment that the SFFs for these ensembles are qualitatively similar, but the GOE has a ramp with slope two instead of one~\cite{GUEChannels}. 

\section{Random Symplectic Dynamics}
\label{sec:symplectic_dynamics}
We now consider the case where $\TRev^2 = -\ident$ and $\mathsf{R} = \Symp{N}$. As in Sec.~\ref{sec:orthogonal_dynamics}, we choose the spectral PDF $\rho^{\,}_{\beta} (\bvec{\lambda})$ to be Gaussian with $\beta = 4$, corresponding to the Gaussian Symplectic Ensemble (GSE). 
However, owing to a duality between the symplectic and orthogonal groups~\cite{Collins_2006,OSp_duality}, it is not necessary to reevaluate averages over the matrix $V$ of eigenvectors for the case $\mathsf{R} = \Symp{N}$. 
Instead, we evaluate averages over $V \in \Symp{N}$ by modifying the results for averages over $V \in \Orth{N}$.

A remarkable duality between tensor contractions of the symplectic and the orthogonal groups allows us to derive exact results for the average time evolution of operators and under Hamiltonians sampled from the GSE in terms of the results for the orthogonal ensembles in Sec.~\ref{sec:orthogonal_dynamics}. Similarly, we show that spectral form factors for the GSE follow from those of the GOE, after accounting for Kramers' degeneracy of the eigenvalues.
\subsection{Orthogonal-Symplectic Duality}
\label{sec:duality}
We first describe a duality between integrals over the symplectic group $\Symp{N}$ and those over the orthogonal group $\Orth{N}$, which allows for the evaluation of averages $\expec_{\text{GSE}} \left[ F (H,\{A_i\})\right]$~\eqref{eq:F of H} over the GSE in terms of averages over the GOE. 
Essentially, integrals over groups with respect to an invariant measure result in projections onto invariant tensors of the group~\cite{Collins_2003, Collins_2006}, and both $\Orth{N}$ and $\Symp{N}$ have a single invariant tensor. 
The invariant tensor for $\mathsf{R} = \Orth{N}$ is the (symmetric) identity tensor $\ident$, and the invariant for $\mathsf{R} = \Symp{N}$ is the antisymmetric tensor $J$~\eqref{eq:T with J}. 
Integrating over the eigenvector matrix $V \in \mathsf{R}$ results in contracting the indices each copy of $V \in \mathsf{R}$ with each other and with copies of the group's invariant tensors. 
The allowed contractions for both $\Orth{N}$ and $\Symp{N}$ are identical, but the corresponding invariant tensors are different. 
In both cases, the result of the integral is a sum over all possible contractions, with weights determined via Weingarten calculus for integrals over representations of groups (and symmetric spaces) with respect to the Haar (uniform) measure~\cite{Collins_2003, Collins_2006, Collins_2021}.

The quantities of interest can be constructed by contracting the operator $\Pi_k \coloneqq \int_{\mathsf{R}} \intd{V} (V\otimes V^\dagger)^{\otimes k}$ with various operators $\{A_i\}$. 
The object $\Pi_k$ may be viewed as a tensor on $\Hilbert^{\otimes k} \otimes (\Hilbert^*)^{\otimes k}$ or, equivalently, an operator on $\Hilbert^{\otimes k}$. 
Averaging $V$ over $\mathsf{R}$ projects onto the commutant $\mathcal{C}_k(\mathsf{R})$ of the diagonal representation of $\mathsf{R}$ on $\Hilbert^{\otimes k}$, where $\rho_{\text{diag}}(V) = V^{\otimes k}$. 
The commutant is equivalent to the set of invariants of the $k$-fold diagonal representation of $\mathsf{R}$ on $\Hilbert^{\otimes k}$, which is also known as the \emph{contraction algebra} of $\mathsf{R}$. 
The projector $\Pi_k$ is a sum over a basis of the contraction algebra with coefficients given by Weingarten functions, which are evaluated by contracting the invariant tensors with themselves~\cite{Collins_2006, Collins_2009, BnB, MehtaRMT}.  

In the case of the GUE, $\mathsf{R} = \Unitary{N}$, and the invariant tensor is the identity $\ident$. 
Importantly, due to invariance of the Haar measure under $V \to U V$, contractions are only allowed between indices attached to a $V$ and those attached to a $V^\dagger$, and so the different contractions correspond to permutations among the indices of the $k$ copies of $V$ and the $k$ copies of $V^\dagger$. 
Hence, the contraction algebra is the group algebra of the symmetric group.
Accordingly, integrating expressions with numerous copies of terms of the form $V A_i V^\dagger$ results in a sum over various contractions of the indices of the operators $A_i$ with each other and the identity~\cite{GUEChannels, MehtaRMT, BnB, Collins_2006}.

For the GOE, $\mathsf{R} = \Orth{N}$, and the invariant tensor is again the identity. 
In contrast to the GUE, contractions are allowed between two copies of $O$ or between two copies of $O^\dagger = O^\trp$. 
As a result, contractions between indices of the $A_i$ terms may result in transposes, in addition to the traces and permutations present in the unitary case, and the resulting contraction algebra is instead the Brauer algebra~\cite{Collins_2006, Collins_2009, MehtaRMT}. 
The Weingarten functions involve factors of $\tr(\ident^2) = N$.

For the GSE, $\mathsf{R} = \Symp{N}$, and the invariant tensor is now the antisymmetric tensor $J$~\eqref{eq:T with J}. 
We also note that the Hilbert space has dimension $2N$ instead of $N$. 
The contraction algebra is still the Brauer algebra, as with the GOE, but the Weingarten functions are altered due to the new invariant tensor, and instead involve factors of $\tr(J^2) = \tr(-\ident) = - 2 N$~\cite{Collins_2006, Collins_2009, MehtaRMT}.
As a result, the Weingarten functions for the GSE and the GOE are related according to
\begin{equation}
    \mathrm{Wg}^{\mathsf{Sp}}(N) = \mathrm{Wg}^{\mathsf{O}}(-2N)\, ,
\end{equation}
where $\mathrm{Wg}^\mathsf{R}$ is the Weingarten function corresponding to a permutation associated with the group $\mathsf{R}$.

As a result, averages taken with respect to the GSE are related to averages over the GOE with a few simple substitutions. 
Denoting by $N$ the number of unique eigenvalues of the random Hamiltonian $H$, the rules for converting a calculation for $\mathsf{R} = \Orth{N}$ to one for $\mathsf{R}=\Symp{N}$ are
\begin{equation}
\label{eq:O to S}
    N \to -2N\, , \quad \, \tr \to -2\tr\, .
\end{equation}
\subsection{Symplectic Channels}
\label{subsec:symplectic_noisy_avg}
The calculation of the averaged time evolution is immediate. We take the result~\eqref{eq:OrthAvgChannel}, and use the replacement rule~\eqref{eq:O to S}. 
We also note that, under symplectic dynamics, the identification of the the even and odd parts of an operator $A$ also involve conjugation by the antisymmetric matrix $J$~\eqref{eq:T with J}. In particular,
\begin{equation}
\label{eq:symp e/o}
    A^\text{S}_\text{e} \coloneqq \frac{1}{2}\left(A + J A^{\trp} J^{-1}\right)\, , A^\text{S}_\text{o} \coloneqq \frac{1}{2}\left(A - J A^{\trp} J^{-1}\right)\, .
\end{equation}
In terms of these operators, the average GSE channel~\eqref{eq:k=1mom} is
\begin{equation}\label{eq:SympAvgChannel}
    \varphi^{(1)}_{\text{S}} (A,t)  = (1-h_{\text{S}}(t))A^\text{S}_{\text{e}} + g_{\text{S}}(t) A^\text{S}_{\text{o}} + h_{\text{S}}(t) \frac{\tr A}{2N} \ident, 
\end{equation}
where the time-dependent amplitudes are modified to
\begin{equation}\label{eq:amplitudesSympChannel}
        g_{\text{S}}(t) = \frac{ \mathcal{R}^{\text{S}}_2(t)+2N}{ (2N+1) 2N} ,\; 
        h_{\text{S}}(t) = \frac{ 4N^2-\mathcal{R}^{\text{S}}_2(t)}{(2N+1) (2N-2)}
        \, ,
\end{equation}
which depend on the the GSE spectral form factor,
\begin{equation}\label{eq:twoPointSFFDefSymp}
    \mathcal{R}^{\text{S}}_2(t) \coloneqq \expec_{\text{GSE}} \sum_{m,n=1}^{2N} \exp(\ii (\lambda_m-\lambda_n)t)\, ,
\end{equation}
where $\{\lambda_n\}$ are the eigenvalues of the random Hamiltonian $H$. We note that symplectic ensembles exhibit Kramers' degeneracy: every eigenvalue is twofold degenerate, which needs to be taken into account when calculating the SFF.
The form of the symplectic channel is analogous to the GOE channel~\eqref{eq:OrthAvgChannel}, where it acts like a depolarizing channel on the symmetric part of the operator $A$, and as pure dephasing on the antisymmetric part of $A$, with the caveat that the notion of ``symmetry'' has been changed from $A = A^{\trp}$ to $A = J A^{\trp} J^{-1}$.

\begin{figure*}[t!]
    \centering
    \includegraphics[width=\linewidth]{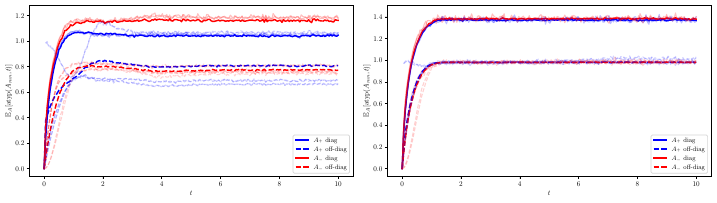}
    \caption{The atypicality of evolved matrix elements $\text{atyp}(A^{\pm}_{m,n},t)$~\eqref{eq:atyp def} for the GSE, averaged over the operator $A$ and over diagonal (solid lines) and off-diagonal (dashed lines) matrix elements, for $N=2$ (left) and $N=8$ (right) unique eigenvalues. As for the GOE (see Fig.~\ref{fig:GOE_atyp}), we consider the symmetric (blue) and antisymmetric (red) parts of the operator $A$ separately, as defined in~\eqref{eq:A_pm for atyp GSE}. The faint curves represent a random selection of particular matrix elements of the given type, which are close to the average over matrix elements. As in the GOE case, the atypicality saturates to an $\Order{1}$ constant with increasing $N$, consistent with sub-Gaussian distribution and exponential concentration about the mean.}
    \label{fig:GSE_typicality}
\end{figure*}

\subsection{Spectral form factors}

Here we consider the two-point SFF~\eqref{eq:twoPointSFFDef} for the GSE. We note that higher-point SFFs are computed analogously. Owing to Kramers' degeneracy, the GSE SFF~\eqref{eq:twoPointSFFDefSymp} reduces to
\begin{equation}
\label{eq:GSE SFF from kappa}
    \mathcal{R}^{\text{S}}_2(t) = 4N + 2\kappa_2^{\text{S}}(t) \, ,
\end{equation}
where, as with the GOE~\eqref{eq:GOE SFF with kappa}, we define the function
\begin{align}
    \kappa^{\text{S}}_2 (t) =\int \hspace{-0.7mm} \thed \lambda_1 \thed \lambda_2 \,\rho_4^{(2)} (\lambda_1, \lambda_2)  \ \ee^{\ii (\lambda_1-\lambda_2) t}  \, .~
    \label{eq:kappaS_2}
\end{align}
As in Sec.~\ref{subsec:SFF 2}, the two-eigenvalue marginal PDF $\rho_4^{(2)} (\lambda_1, \lambda_2) $ is evaluated via a kernel determinant~\eqref{eq:2eig pdf}. The analogue of the expressions \eqref{eq:GOE_kernel} and \eqref{eq:determinantGOE} for the GSE is then
\begin{multline}
    \rho_4^{(2)}(x,y) = \frac{1}{2}\big(\tilde{S}(x,x)\tilde{S}(y,y)-\tilde{S}(x,y)\tilde{S}(y,x)\\+ D(x,y)I(x,y)\big)\, ,
\end{multline}
in terms of the same proxy functions used for the GOE~\eqref{appeq:proxyFuncs}, evaluated at $2N+1$.  
In contrast to the two-eigenvalue marginal PDF $\rho_1^{(2)} (\lambda_1, \lambda_2) $~\eqref{eq:determinantGOE} for the GOE, the expression above does not involve the function $J$~\eqref{eq:J_Ndef}, but only the related function $I$~\eqref{eq:IFT}. 
Next, we recover an expression for the GSE SFF in terms of the GOE function $\kappa^{\mathrm{O}}_2(t)$~\eqref{eq:kappaO_2}, 
\begin{align}
    \kappa^{\text{S}}_2 (t) = \kappa^{\text{O}}_2 (t) + \sum_{j=0}^{N-1}
        \sqrt{\frac{j+1}{2} }
         \Bigg( Z_{j,j+1}(t)
         - Z_{j+1,j}(t) \Bigg) \, ,
\end{align}
where $Z_{i,j}(t)$ is defined in \eqref{eq:Z_gf}, and the SFF follows via \eqref{eq:GSE SFF from kappa}. All three SFFs are plotted in Fig.~\ref{fig:GOESFF}.

\subsection{Typicality of the symplectic channel}
\label{sec:GSE atyp}

We now characterize the extent to which the average symplectic channel $\varphi^{(1)}_{\text{S}}(A,t)$~\eqref{eq:SympAvgChannel} captures a \emph{typical} instances of noisy evolution~\eqref{eq:HeisenbergInstance} under a \textT-even Hamiltonian drawn from the GSE. 
The analysis is identical to that of Sec.~\ref{sec:GOE atyp}, and involves calculating the same moments test $\text{atyp}(A,t)$~\eqref{eq:atyp def}, evaluated with respect to the GSE. 
Plots of the atypicality for $N = 2$ and $N=8$ appear in Fig.~\ref{fig:GSE_typicality} (note that the Hilbert space has dimension $2N$).
In analogy to the GOE case~\eqref{eq:A_pm for atyp}, the symmetric and antisymmetric operators $A_{\pm}$ are drawn according to
\begin{equation}
    \label{eq:A_pm for atyp GSE}
    A_{\pm} \coloneqq \frac{1}{2} \left( A \pm J A^{\trp} J^{-1} \right) ~~,~~~ A \sim \text{GUE}(0,1/2N)
\end{equation}
where $A$ is drawn from the $2N \times 2N$ GUE with variance $1/2N$, and we average over the choice of operator $A$. 
We note that $A_+$ is distributed according to the GSE. 

The atypicalities plotted in Fig.~\ref{fig:GSE_typicality} results are qualitatively similar to those observed for the GOE (see Fig.~\ref{fig:GOE_atyp}). 
In particular, we note that generic matrix elements are typical -- i.e., the atypicality is small or zero -- at small $t$, with the exception of matrix elements that are identically zero at $t=0$. 
As in the GOE case, the nonzero atypicality of these elements arises from taking the $t \to 0^+$ limit. 
Once again, the maximal atypicality occurs at a time that coincides with the lowest point of the dip of the two-point SFF~\eqref{eq:GSE SFF from kappa}. 
Finally, the atypicality saturates to an $\Order{1}$ constant at late times, for all $N$, as in the GOE case. 
This indicates sub-Gaussian tails of the distribution of matrix elements, and so we infer that the matrix elements are exponentially concentrated about the mean. 
Thus, as in the GOE case, the atypicality of the average GSE channel is bounded from above, and $\varphi^{(1)}_{\text{GSE}}(A,t)$ is reflective of a typical instance of the random unitary evolution~\eqref{eq:HeisenbergInstance}. 

\section{Noisy \textT-even channels}
The average noisy channel~\eqref{eq:k=1mom} for both the GOE and GSE can be written in the combined form
\begin{equation}\label{eq:OrthChannelReprint}
    \varphi^{(1)}_{\mathcal{E}} (A,t)  = (1-h_{\mathcal{E}}(t)) A^{\mathcal{E}}_{\text{e}}+ g_{\mathcal{E}}(t) A^{\mathcal{E}}_{\text{o}} + h_{\mathcal{E}}(t) \frac{\tr A}{\tr \ident} \ident\, ,
\end{equation}
where ${\mathcal{E}}$ is the GOE or GSE; the functions $g_{\mathcal{E}}(t)$  and $h_{\mathcal{E}}(t)$ are defined in \eqref{eq:amplitudesOrthChannel} and \eqref{eq:amplitudesSympChannel}, respectively; and the operators $A^{\mathcal{E}}_{\text{e}/\text{o}}$ are defined in \eqref{eq:orth e/o} and \eqref{eq:symp e/o}, respectively.

The channel $\varphi^{(1)}_{\mathcal{E}} (A,t) $ is peculiar in that it contains a term proportional to $A^{\trp}$, which is not common among the quantum channels typically associated with noise~\cite{QC_book}. Here we discuss the salient features of the \textT-even noisy channel $\varphi^{(1)}_{\mathcal{E}} (A,t) $, often treating the functions $g_{\mathcal{E}}$ and $h_{\mathcal{E}}$ as parameter inputs to the channel, rather than time-dependent functions. In particular, we compare the \textT-even noisy channel~\eqref{eq:OrthChannelReprint} to the depolarizing channel $\varphi^{(1)}_{\text{U}}(A,t)$ that recovers upon averaging over the GUE~\cite{GUEChannels}. In particular, $\varphi^{(1)}_{\mathcal{E}} (A,t) $ can be viewed as a depolarizing channel on the \textT-even (symmetric) part $A^{\mathcal{E}}_{\text{e}}$ of the operator $A$ along with a damping channel on the \textT-odd (antisymmetric) part $A^{\mathcal{E}}_{\text{o}}$. In this sense, the effect of the channel on a given operator $A$ depends strongly on whether $A$ is even or odd under the action of time reversal $\TRev$~\eqref{eq:timeReversalState}.
\subsection{Comparison to the random unitary channel}
\label{subsec:randomUnitaryComp}
\begin{figure}[t!]
    \centering
    \includegraphics[width=1\linewidth]{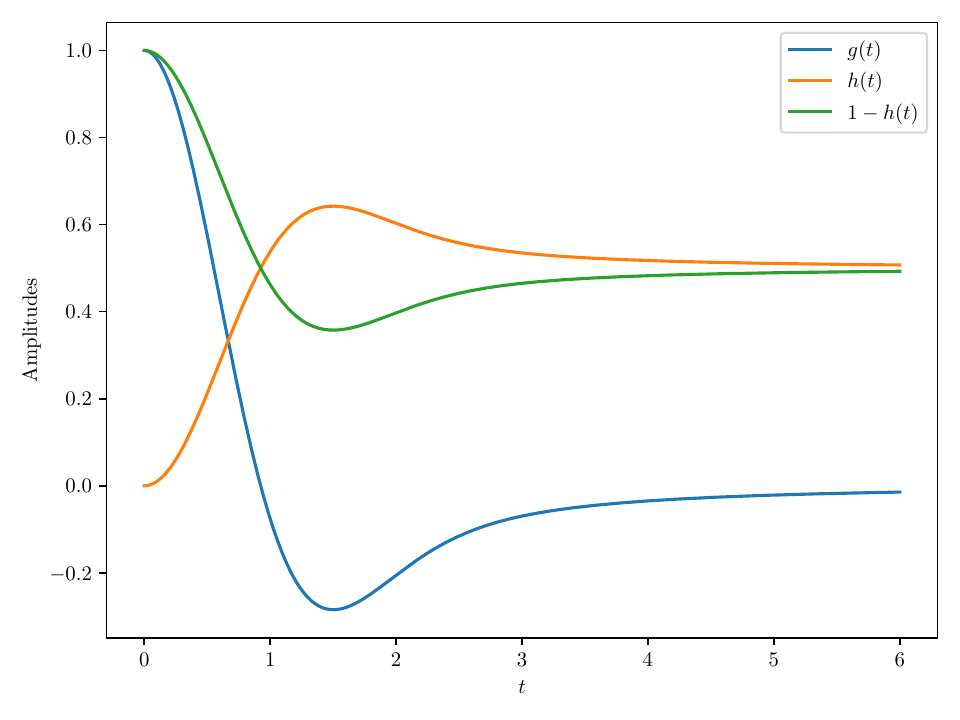}
    \caption{The amplitudes in the orthogonal channel~\eqref{eq:OrthAvgChannel} for a qubit ($N=2$). Note that $g(t)$ realizes negative values at intermediate times.}
    \label{fig:amplitudes of orth channel}
\end{figure}
We begin by recalling the random unitary channel, which has the simple depolarizing form~\cite{GUEChannels}
\begin{equation}\label{eq:unitaryChannel}
    \varphi_\mathrm{U}^{(1)}(A,t) = \left( 1-f(t) \right) A + f(t) \frac{\tr{A}}{N}  \ident\, ,
\end{equation}
where $f(t) = (N^2-\mathcal{R}^{\text{U}}_2(t))/(N^2-1)$, with $\mathcal{R}^{\text{U}}_2(t)$ the SFF~\eqref{eq:twoPointSFFDef} for the GUE~\cite{GUEChannels}. 
The most obvious difference between the time-reversal symmetric channel~\eqref{eq:OrthChannelReprint} and the unitary channel above is that the former is manifestly basis dependent. 
In the unitary channel, both the operator $A$ and the identity $\ident$ are basis independent. 
However, random orthogonal channel contains a term proportional to the transpose $A^{\trp}$, which is basis dependent (i.e., $U A^{\trp} U^{\dagger} \neq (U A U^{\dagger})^{\trp}$ for generic unitaries $U$). 
However, this is to be expected: The representation of time-reversal symmetry fixes a preferred basis in which $H = H^\trp = H^*$, and this property is not preserved by generic unitary changes of basis $U \in \Unitary{N}$, but is instead preserved by orthogonal changes of basis $O \in \Orth{N}$.

An interesting scenario arises when the operator $A$ is symmetric, corresponding to $A = A^{\trp}$~\eqref{eq:orth e/o} and $A = J A^{\trp} J^{-1}$~\eqref{eq:symp e/o} for the GOE and GSE. 
Because $A_{\text{o}}^{\mathcal{E}}$ is identically zero, the \textT-even channel~\eqref{eq:OrthChannelReprint} acts on a symmetric operator $A$ as a depolarizing channel of the same form as the GUE channel~\eqref{eq:unitaryChannel}, with $f(t)$ replaced by $ h_{\mathcal{E}} (t)$. 
We note that the functions $f(t)$ and $ h_{\mathcal{E}} (t)$ do not have the same value for any given $t$, and the range of possible values are also different. 
Nonetheless, the \textT-even channel takes the form of a depolarizing channel when $A = A^{\mathcal{E}}_{\text{e}}$ is symmetric in the sense defined by \textT.

The \textT-even channel~\eqref{eq:OrthChannelReprint} is distinct from the depolarizing channel when acting on observables that are not symmetric. 
When $A$ is antisymmetric -- meaning that $A = - A^{\trp}$ for the GOE or $A = - J A^{\trp} J^{-1}$ for the GSE -- the \textT-even channel acts as a pure damping channel, with $\varphi^{(1)}_{\mathcal{E}}(A^{\mathcal{E}}_{\text{o}},t) = g_{\mathcal{E}}(t) A_\text{o}^{\mathcal{E}}$, where $g_{\mathcal{E}}(0)=1$ and $g_{\mathcal{E}} \to 0$ for $t \gtrsim N$, so that 
$\varphi^{(1)}_{\mathcal{E}}(A^{\mathcal{E}}_{\text{o}},t) = 0$ at late times. 
We also note that there is a time $t_* \ll N$ for which $\mathcal{R}^{\mathcal{E}}_2 (t_*) = N$, so that $g_{\mathcal{E}} (t_*) = 0$. 
Most generally, when $A$ has both symmetric and antisymmetric components, the damping coefficient annihilates the antisymmetric part of $A$ at late times. 

Finally, an important distinction compared to the GUE is that, for both the GOE and GSE, the coefficients $g_{\mathcal{E}}(t)$ and $h_{\mathcal{E}}(t)$ can become negative. We plot the three amplitudes that appear in the orthgonal channel~\eqref{eq:OrthAvgChannel} in Fig.~\ref{fig:amplitudes of orth channel}. 
\subsection{The role of symmetry}
\label{subsec:symmetry}

The behavior of the noisy \textT-even channel $\varphi^{(1)}_{\mathcal{E}}(A,t)$~\eqref{eq:OrthChannelReprint} depends on whether the operator $A$ is even, odd, or mixed under (\emph{i}) transposition~\eqref{eq:orth e/o}, in the case of the GOE or (\emph{ii}) transposition and conjugation by $J$~\eqref{eq:symp e/o}, in the case of the GSE. 
However, one might na\"ively expect that the behavior of the \textT-even channel~\eqref{eq:OrthChannelReprint} would instead be sensitive to whether $A$ is even, odd, or mixed under the action of \emph{time reversal} $\TChan (A) = \TRev^{\dagger} A \TRev$. 
This would correspond to whether $A$ is equal to $\pm A^*$ in the case of the GOE, and whether $A$ is equal to $\pm J^{-1} A^* J$ in the case of the GSE. 
For the GOE, when the operator $A$ is Hermitian (i.e., when $A$ is an observable), these two notions of symmetry are equivalent. In this case, $A = A^{\dagger}$ implies that $A^* = A^{\trp}$; thus, an observable is even (odd) under the action of $\TRev$ if it is even (odd) in the sense of \eqref{eq:orth e/o} for the GOE. 
For the GSE, this only holds for observables that commute with $J$~\eqref{eq:T with J}. 
Most generally, the behavior of the GOE channel is sensitive to whether $A = \pm A^{\trp}$, and the behavior of the GSE channel is sensitive to whether $A = \pm J A^{\trp} J^{-1}$. 

Crucially, elementary considerations rule out the possibility of $\TChan(A)$ appearing explicitly in the \textT-even channel $\varphi^{(1)}_{\mathcal{E}}(A,t)$~\eqref{eq:OrthChannelReprint}. Specifically, the channel is a \emph{linear} map, while complex conjugation $\mathcal{K}(A)$ and time reversal $\TChan (A)$ are both \emph{anti}linear, and are thus forbidden from appearing. In contrast, the transpose is a linear operation, and is therefore allowed.

While the appearance of the transpose in the \textT-even channel may be surprising, we now trace its origins to time-reversal symmetry. 
Demanding that the noisy Hamiltonian $H$ that generates time evolution satisfies $\TChan(H) = \TRev^\dagger H \TRev = H$ restricts the eigenstates of $H$ to have purely real entries (in the basis in which $\TRev = K$ for the GOE, or where $\TRev = J K$ for the GSE). 
For convenience, we first consider the GOE case, in which $\TRev = K$, so that the matrix of eigenvectors of $H$ belongs to the orthogonal group $\mathsf{R} = \Orth{N}$ (instead of $\mathsf{R}=\Unitary{N}$ when $H$ is not time-reversal symmetric).
Equivalently, the subset of $\Unitary{N}$ that preserves $H = H^*$ is precisely $\Orth{N}$ (recall that the GOE is rotation invariant). 
At late times $t \gg 1$, the eigenvalues of $\ee^{\ii Ht} $ are evenly distributed about the unit circle, due to level repulsion (see Sec.~\ref{subsec:randomUnitaryComp}). 
Considering the onefold channel
\begin{align}
    \varphi^{(1)}_{\mathcal{E}} (A,t) 
    = \notag 
    & \int \intd{\lambda} \rho^{\,}_{\beta} (\lambda) \, \ee^{\ii (\lambda_m-\lambda_n) t} \times \\
    & \int_{\Orth{N}} \intd{\mu(V)} V \ketbra{m}{m} V^\trp A V \ketbra{n}{n} V^\trp \, ,
\end{align}
at late times, $\int \intd{\lambda} \rho^{\,}_{\beta} (\lambda) \, \ee^{\ii (\lambda_m-\lambda_n) t}$ evaluates to $\kron{mn}$, so that the onefold channel projects onto a symmetric subspace (similar to averaging over Haar-random unitaries). 
The result is
\begin{equation}
    \varphi^{(1)}_{\mathcal{E}} (A,t) =
    \sum_m \int \intd{\mu(V)} V \KBop{m}{m}V^\trp A V \KBop{m}{m} V^\trp \, ,
\end{equation}
where the integral is taken over $V \in \Orth{N}$ with respect to the uniform (Haar) measure $\intd{\mu(V)}$. 

Thus, at late times, the onefold channel is sensitive only to the diagonal elements of the matrix $V^\trp A V$. 
However, if $A = - A^{\trp}$ is antisymmetric, then $V^{\trp} A V$ is also antisymmetric for any $V \in \Orth{N}$, and so the diagonal elements -- and thus, the onefold channel -- vanish. This is not the case at intermediate times, however, where the channel does not realize a projection onto symmetric operators.

Importantly, the appearance of the transpose in the \textT-even channel~\eqref{eq:OrthChannelReprint} is \emph{not} an artifact of the choice of Gaussian ensemble, but of time-reversal symmetry combined with level repulsion and rotation invariance. 
The set of transformations that preserve time-reversal symmetry of a Hamiltonian $H$ correspond to orthogonal rotations $V \in \Orth{N}$. 
Next, level repulsion guarantees that, at late times, any $\Orth{N}$-invariant ensemble projects onto the space of symmetric operators (as prescribed by the Brauer algebra), which are defined by the transpose. 
This is independent of the choice of spectral distribution. 

Finally, we comment that similar arguments apply to the case of symplectic ensembles with $V \in \Symp{N}$. 
However, we do not evaluate the GSE channel directly, but rather invoke the orthogonal-symplectic duality discussed in Sec.~\ref{sec:duality}. 
Still, the argument is similar, except that one must account for Kramers degeneracy in computing the late-time spectral average, which results in pairing of degenerate eigenstates and the appearance of the matrix $J$~\eqref{eq:T with J}. 
However, the contraction algebra for $V \in \Symp{N}$ is still the Brauer algebra, as for the orthogonal case. The result is a modified notion of symmetry, $A = J A^{\trp} J^{-1}$.

\subsection{Other channels involving transposition}

Although the quantum-information literature has a vast zoo of quantum channels, the appearance of the transpose is surprisingly rare. 
This is partly due to the fact that the transpose map $\rho \mapsto \rho^{\trp}$ is not a valid quantum channel: It is positive but not completely positive. 
As a result, the transpose can only appear in combination with other terms that ensure complete positivity. 
The most general family of channels $\Phi$ that feature the transpose and are unitarily covariant (i.e., $\Phi$ commutes with conjugation by any unitary) corresponds to~\cite{HolevoBook}
\begin{equation}
    \label{eq:gen transpose channel}
    \Phi_{\text{gen}} (A) = a A+ b A^{\trp} + \frac{c}{N} \tr ( A) \ident \, ,~
\end{equation}
which realize CPTP maps (i.e., quantum channels) for real coefficients $a$, $b$, and $c$ satisfying $a+b+c=1$, $c \geq N \abs{b}$, and $a+b/N + c/N^2 \geq 0$, which follows from requiring positivity of the Choi matrix associated with $\Phi_{\text{gen}}$~\cite{Choi, QC_book, HolevoBook}.

However, we stress that the general family of channels $\Phi_{\text{gen}}$ is not physically motivated, but merely a general class of channels that include transposition. 
Nonetheless, several physically motivated channels have been identified within this family, which also includes the \textT-even channel~\eqref{eq:OrthChannelReprint}. 

A common restriction on the unitarily covariant channels $\Phi_{\text{gen}}$~\eqref{eq:gen transpose channel} is to set $a=0$, which realizes the transpose-depolarizing channel~\cite{WernerEPR,WernerHolevo,HolevoBook}, often written as
\begin{equation}
    \label{eq:transpose depolarizing}
    \Phi_{\text{TD}} (A) = p A^{\trp} + \frac{1-p}{N} \tr ( A ) \ident \, ,~~
\end{equation}
which is a CPTP map for $p \in [-\frac{1}{N-1},\frac{1}{N+1}]$. 

Of particular interest is the Werner-Holevo (WH) channel~\cite{WernerEPR,WernerHolevo,HolevoBook}, 
which is a transpose-depolarizing channel~\eqref{eq:transpose depolarizing} where $p$ is set to its minimum value -- i.e., 
\begin{equation}
\label{eq:Holevo Werner}
    \Phi_{\text{WH}}(A) = \frac{1}{N-1}
    \left(\tr(A)\ident - A^\trp\right) \, .
\end{equation}
For a single qubit ($N=2$), the WH channel is closely related to the universal $\mathsf{NOT}$ gate, which is the map that comes closest to mapping an arbitrary input state $\ket{\psi}$ to an orthogonal state~\cite{UNOT}. 

We note that the WH channel is not motivated by particular physical scenarios, but was instead concocted to disprove a particular conjecture in quantum information theory~\cite{WernerHolevo}. However, in the context of qutrits ($N=3$), a noisy variant of the WH channel can be interpreted as the average result of applying random rotations about random axes to the system~\cite{NoisyHolevoWerner}. The noisy WH channel takes the form 
\begin{equation}
\label{eq:noisy WH}
    \Phi_\text{NWH}(A) = (1-x)A + \frac{x}{N-1}\left(\tr (A ) \ident - A^\trp\right) \, ,
\end{equation}
where the real number $x$ parametrizes the strength of the WH channel in the mixture with the identity map. 

We observe that the noisy WH channel can be viewed as a particular instance of the general, unitarily covariant channels $\Phi_{\text{gen}}$~\eqref{eq:gen transpose channel}, with $a = 1-x$, $b = -x/(N-1)$, and $c=N x/(N-1)$, which is a valid CPTP map for $x \in [0,1]$. 
A natural question to ask is whether there is a connection between the noisy WH channel $\Phi_{\text{NWH}}$~\eqref{eq:noisy WH} and the \textT-even channel~\eqref{eq:OrthChannelReprint} at late times, where only the symmetric part of the input $A$ survives. 
The value of $x$ for which the antisymmetric part of $A$ vanishes (i.e., where $A$ and $A^{\trp}$ have equal coefficients) corresponds to
\begin{equation*}
    x^* = \frac{N-1}{N-2}  > 1 \, ,~~
\end{equation*}
which is incompatible with complete positivity. In this sense, neither the noisy Werner-Holveo channel~\eqref{eq:noisy WH} nor any of the transpose-depolarizing channels~\eqref{eq:transpose depolarizing} are related to time-reversal symmetry. 

\section{Discussion}

In this work, we have extended the analytical toolbox of Ref.~\citenum{GUEChannels} -- which models generic noisy quantum dynamics -- to systems with time-reversal symmetry $\TRev$. 
Instances of the noisy evolution are captured by random, \textT-even Hamiltonians, which are related to one another either by orthogonal transformations $O \in \Orth{N}$ or symplectic transformations $S \in \Symp{N}$, depending on whether $\TRev^2 = \pm \ident$. 
Our main result is the noisy \textT-even channel $\varphi^{(1)}_{\mathcal{E}}(A,t)$~\eqref{eq:OrthChannelReprint}, which captures the average over a rotation-invariant ensemble of \textT-even Hamiltonians (i.e., an ensemble without a preferred basis), with coefficients that follow from the appropriate spectral form factor (SFF). 
We derive explicit results for both the Gaussian Orthogonal Ensemble (GOE) and Gaussian Symplectic Ensemble (GSE); exact expressions for the SFF for any dimension $N$ have not been previously reported, as far as we are aware. 

Compared to the Gaussian Unitary Ensemble (GUE) studied in Ref.~\citenum{GUEChannels} in the absence of \textT, the \textT-even channel $\varphi^{(1)}_{\mathcal{E}}(A,t)$ contains a term proportional to $A^{\trp}$, which projects onto the symmetric part of the operator $A$ at late times $t \gtrsim N$. 
As in the GUE case, our results are readily extended to describe \textT-even noise with additional symmetries and/or constraints by drawing independent GOE or GSE unitaries for each of the independent subspaces defined by the additional symmetry or constraint~\cite{GUEChannels, U1FRUC, ConstrainedRUC, MIPT}.
We also provide the tools necessary to compute higher moments of the random dynamics, with further details in a \texttt{Mathematica} notebook~\cite{notebook2}, and explicitly derive a notion of atypicality of the time-evolved matrix elements $A_{mn}(t)$ in terms of these higher moments. 
In the low-noise regime -- corresponding to $t \ll 1$ -- the matrix elements are highly concentrated, so that the average channel accurately reflects a typical instance of the noise, making it a robust phenomenological model for generic experimental shots, as in the GUE case. 
Additionally, we find evidence that the tails of the distribution of $A_{mn}(t)$ vanish at least as fast as those of a Gaussian, even for large $t$ and $N$.

A central result of our analysis is that imposing \textT fundamentally alters the structure of the resulting quantum channel, compared to the \textT-breaking noise models described by the GUE. This departure is the result of the transpose term $A^{\trp} \subset \varphi^{(1)}_{\mathcal{E}}(A,t)$, which ensures that the antisymmetric part of $A$ vanishes at late times $t \gtrsim N$. (The symmetric part of $A$ is given by $(A + A^{\trp})/2$ for orthogonal ensembles~\eqref{eq:orth e/o} and $(A+ JA^{\trp}J^{-1})/2$ for symplectic ensembles~\eqref{eq:symp e/o}.) The term arises due to the combination of rotation invariance, level repulsion, and, most importantly, time-reversal symmetry \textT. 

The appearance of the transpose term in the \textT-even channel has profound physical consequences, as it leads to different action of $\varphi^{(1)}_{\mathcal{E}}(A,t)$ on the symmetric and antisymmetric parts of the input operator $A$. When the operator $A$ is symmetric (or, equivalently, if $A$ is a \textT-even observable), then $\varphi^{(1)}_{\mathcal{E}}(A,t)$ acts as a standard depolarizing channel, as in the generic, \textT-breaking case captured by GUE~\cite{GUEChannels}.
When the operator $A$ is antisymmetric (or, equivalently, if $A$ is a \textT-odd observable), then $\varphi^{(1)}_{\mathcal{E}}(A,t)$ acts as a damping channel, so that the \textT-odd part of $A$ vanishes at late times (i.e., strong noise). 

These results offer immediate and practical utility for the quantum information and quantum simulation communities. 
The distinct phenomenological signature of the \textT-even channel provides a powerful diagnostic tool for characterizing the underlying physical mechanisms of noise in near-term devices. In particular, by measuring the behavior of \textT-even versus \textT-odd observables under noisy operations, an experiment can effectively distinguish between \textT-symmetric and \textT-breaking noise sources. For instance, if \textT-odd observables rapidly decay under the noise, one can rule out \textT-odd sources of noise, such as stray magnetic, as being the dominant mechanism. Conversely, if \textT-even and \textT-odd observables are similarly affected by the noise, one may conclude that the dominant mechanism breaks \textT. 
In this sense, our framework allows for a physics-informed approach to noise characterization that allows one to determine more information than na\"ive methods, but without the prohibitive overhead of various tomographic methods.

Ultimately, our work demonstrates that the underlying symmetries of a noise source explicitly dictate the mathematical form of the quantum channel that reflects the average noisy evolution. The \textT-symmetric framework presented herein -- combined with  alongside our previous results for \textT-breaking systems~\cite{GUEChannels} -- establishes a versatile, unified toolbox for modeling structured quantum noise. Leveraging this toolbox to design targeted error-mitigation strategies and extending these RMT methods to the remaining Altland-Zirnbauer symmetry classes remain exciting avenues for future research.

\section*{Acknowledgements}This work was begun with support
from AFOSR grant FA9550-20-1-0222, and concluded with support
from DOE grant DE-SC0021346. 
A.J.F. acknowledges support from the Professional Research Experience Program (PREP)
operated jointly by NIST and the University of Colorado. 

This manuscript is a contribution of the National Institute of Standards and Technology and is not subject to copyright in the United States. The views and conclusions contained herein are those of the authors and should not be interpreted as representing the official policies or endorsements, expressed or implied, of NIST or the U.S. Government. This manuscript has not been subjected to full technical review by NIST, as it is intended for publication in an external peer-reviewed journal.

Certain commercial software is identified in this paper to foster understanding. Such identification does not imply recommendation or endorsement by NIST, nor does it imply that the software identified is necessarily the best for its purpose. 

\appendix

\renewcommand{\thesection}{\Alph{section}}
\renewcommand{\thesubsection}{\thesection.\arabic{subsection}}
\renewcommand{\thesubsubsection}{\Alph{section}.\arabic{subsection}.\arabic{subsubsection}}
\renewcommand{\theequation}{\thesection.\arabic{equation}}

\section{Orthogonal Ensemble Average}
\label{app:OrthAverages}
Consider the evolution operator $U_G (t) = \ee^{-\ii G t}$~\eqref{eq:HeisenbergInstance} in the eigenbasis of the random Hamiltonian $G$ -- i.e., 
\begin{equation}\label{eq:timeEvolExpanded}
    \ee^{-\ii Gt} = \sum_{j,k,m=0}^{N-1} 
    \ee^{-\ii t\lambda_m} V^{\vpd}_{mj} V^\dag_{mk} \KBop{j}{k}\; ,~
\end{equation}
where $V \in \Orth{N}$ is the matrix of eigenvectors of $G$; denoting by $\ket{v_m}$ the normalized eigenvector of $G$ corresponding to the eigenvalue $\lambda_m$, we have that $V_{mj} = \inprod{j}{v_m}$. 
Using this decomposition, we write a time-evolved operator~\eqref{eq:HeisenbergInstance} as
\begin{multline}\label{appeq:A(t)decomposition}
    A_G(t) = \sum_{\mu,\nu=0}^{N-1}
    \sum_{m,n=0}^{N-1} \ee^{-\ii t (\lambda_n-\lambda_m)}\sum_{j,k=0}^{N-1} A_{kj}\KBop{\mu}{\nu}\\
    \times \left[V^{\vpd}_{n\mu} V^{\vpd}_{mj}V^\dag_{nk}V^\dag_{m\nu}\right]\; .
\end{multline}
So far, the calculation is the same as in the GUE case considered in Ref.~\citenum{GUEChannels}. 
The difference realizes when we average over eigenvalues and eigenvectors, where now $V \in \Orth{N}$ is orthogonal instead of unitary, and the eigenvalues are drawn from the $\beta=1$ distribution $\rho_1 (\bvec{\lambda})$~\eqref{eq:GaussianSpectralDensity}. 

As with the GUE, rotation invariance dictates that the appropriate ensemble for $V$ is the uniform (Haar) measure over $\Orth{N}$. 
The procedure for performing such averages appears in Ref.~\citenum{Collins_2009}, and for expressions with two copies of both $V$ and its conjugate $V^\dagger$, averaging over $\Orth{N}$ leads to
\begin{align}\label{appeq:OrthAverageCollins}
    \expec_{\Orth{N}} &\left[V^{\vpd}_{n \mu }V^{\vpd}_{mj} V^\dagger_{n k} V^\dagger_{m,\nu} \right] \notag \\
    =& \wg{O}{1^2}{N}\left[\delta_{\mu k}\delta_{j\nu} + \delta_{nm}(\delta_{\mu j}\delta_{k \nu} + \delta_{\mu \nu}\delta_{kj})\right] \notag \\
    +& \wg{O}{2}{N}\big[\delta_{\mu j}\delta_{k\nu} + \delta_{\mu \nu}\delta_{kj} \notag \\
    &+ \delta_{nm}(\delta_{\mu k}\delta_{j\nu} + \delta_{\mu \nu}\delta_{jk}+ \delta_{\mu k}\delta_{j\nu}+\delta_{\mu j}\delta_{k\nu})\big]\; ,
\end{align}
where the Weingarten function $\wg{O}{\cdot}{N}$ depends only on the length of the cycles that result from contractions. 
The argument $1^2$ means that the contractions form two cycles of length one, while the argument $2$ denotes a single cycle of length two. 

Averaging $A_G(t)$~\eqref{eq:HeisenbergInstance} over GOE Hamiltonians $G$ results in the average GOE channel~\eqref{eq:k=1mom}, which we write as
\begin{equation}\label{appeq:EaveragedChannel}
    \varphi^{(1)}_\mathcal{E}(A,t) = \int \thed \bvec{\lambda} \, \rho(\bvec{\lambda})\int \thed \mu(V)\,  A_{G} (t)\, ,
\end{equation}
where $G$ depends on $V$ and $\bvec{\lambda}$ and we take $\rho(\bvec{\lambda}) = \rho_1(\bvec{\lambda})$~\eqref{eq:GaussianSpectralDensity}.

Next, we introduce the trace of the evolution operator,
\begin{equation}
    Z(t) \coloneqq \tr \left(  U_G(t) \right) = \sum_{m=0}^{N-1}
    \ee^{-\ii t \lambda_m} \, ,~
\end{equation}
in terms of which we write
\begin{align}
    \int \thed \mu(V)\,  A_G(t) =&
    \wg{O}{1^2}{N} \left[|Z(t)|^2 A + N(A^\trp + \trace(A) \ident )\right] \notag \\
   \vphantom{\int} &+\wg{O}{2}{N} \, \left[ |Z(t)|^2(A^\trp + \trace(A) \ident ) \right. \notag \\
   &~+ \left. N(A + \trace(A) \ident +A + A^\trp)\right] \, .
\end{align}
where the various terms above are ordered in the same way as in the expression for twofold $\Orth{N}$ averages~\eqref{appeq:OrthAverageCollins}.

The next part of the average is the spectral integral, which only affects the $\abs{Z(t)}^2$ terms above. 
The average of $\abs{Z(t)}^2$ with respect to the eigenvalue PDF $\rho_{\mathcal{E}}(\bvec{\lambda})$ is precisely the two-point SFF $\mathcal{R}^{\mathcal{E}}_2(t)$~\eqref{eq:twoPointSFFDef}, and we find that
\begin{align}\label{appeq:GOEChannel}
    \varphi_\mathcal{E}(A,t) =&
    \wg{O}{1^2}{N} \left[\mathcal{R}^{\mathcal{E}}_2(t) A + N(A^\trp +  \trace(A) \ident)\right] \notag \\
   \:\,+&\wg{O}{2}{N} \big[\mathcal{R}^{\mathcal{E}}_2(t)(A^\trp +  \trace(A) \ident) \notag \\
   +&N(A + \trace(A) \ident +A + A^\trp)\big] \, ,
\end{align}
where the two-point SFF is given by
\begin{equation}\label{appeq:generalSFF}
    \mathcal{R}^{\mathcal{E}}_2(t) = \int \thed \bvec{\lambda} \, \rho_{\mathcal{E}}(\bvec{\lambda}) \abs{Z(t)}^2\, ,
\end{equation}
for any Hamiltonian ensemble $\mathcal{E}$ that is invariant under $\Orth{N}$ rotations and described by the spectral PDF $\rho_{\mathcal{E}} (\bvec{\lambda})$. 

Evaluating the Weingarten functions for $\Orth{N}$ leads to
\begin{align*}
    \varphi_\mathcal{E}(A,t) &= \frac{(N+1)\mathcal{R}^\mathcal{E}_2(t)-2 N}{N(N+2)(N-1)} A \notag \\
    &~~~+\frac{(N^2-\mathcal{R}_2(t))}{N(N+2)(N-1)} \left( A^\trp+\trace(A) \ident \right) \,.
\end{align*}
A more useful formulation of the average orthogonal channel recovers upon considering the symmetric and antisymmetric parts of the operator $A$~\eqref{eq:orth e/o}, where we find that
\begin{equation}\label{appeq:orthogonalChannelTSymmetrized}
    \varphi_\text{O}(A,t) =
    [1-h_{\text{O}}(t)]A_\text{e}+g_{\text{O}}(t) A_\text{o}+
    \frac{h(t)}{N}  \trace(A)\ident\,, ~
\end{equation}
where the amplitudes above are given by 
\begin{align*}
    g_{\text{O}} (t) &= \frac{ \mathcal{R}^\mathcal{E}_2(t)-N}{N (N-1) } \\
    h_{\text{O}}(t) &= \frac{ N^2-\mathcal{R}^\mathcal{E}_2(t) }{(N+2)(N-1)} \tag{\ref{eq:amplitudesOrthChannel}}
    \;,
\end{align*}
in terms of the relevant two-point SFF $\mathcal{R}^\mathcal{E}_2(t)$~\eqref{appeq:generalSFF}, which we evaluate exactly for the GOE for any $N$ in Sec.~\ref{subsec:SFF 2}.

Restricting to the GOE -- where $\rho_{\mathcal{E}} (\bvec{\lambda})$ is given by $\rho_1 (\bvec{\lambda})$~\eqref{eq:GaussianSpectralDensity} -- we make several observations. 
First, at $t=0$, $\mathcal{R}^{\text{O}}_2(t) = N^2$, so that $h_{\text{O}}(t) = 0$ and $g_{\text{O}}(t) = 1$, and $\varphi_\text{O}(A,0) = A_{\text{e}} + A_{\text{o}} = A$. 
Second, for $t \gtrsim N$, we find that $\mathcal{R}^{\text{O}}_2(t) \to N$, so that $g_\text{O}(t) \to 0$ and $h_{\text{O}}(t) \to N/(N+2)$. 
Thus, at late times -- or, in the limit of strong noise -- the antisymmetric term proportional to $A_{\text{o}}$ vanishes from $\varphi_\text{O}(A,t \gtrsim N)$. 
Moreover, if the operator $A$ is purely antisymmetric -- i.e., if $A = -A^{\trp}$ -- we find that $\varphi_\text{O}(A_\text{o},t) = g_{\text{O}}(t) A_\text{O}$ realizes a decay channel, which interpolates between $\varphi_\text{O}(A,t=0) = A$ and $\varphi_\text{O}(A,t \gtrsim N) = 0$ when $A = - A^{\trp}$.
Finally, if the operator $A$ is purely symmetric -- i.e., if $A = A^{\trp}$, like the GOE Hamiltonian $G$ -- we find that 
\begin{equation*}
    \varphi_\text{GOE}(A_\text{e},t) = \frac{\mathcal{R}^{\text{O}}_2(t)+N-2}{(N+2)(N-1)} A_\text{e}+\frac{\left( N^2-\mathcal{R}^{\text{O}}_2(t)\right) \trace(A_\text{e}) }{N(N+2) (N-1)}\ident \, ,~
\end{equation*}
which realizes a \emph{depolarizing channel}, in analogy to the average GUE channel~\cite{GUEChannels}. 
For comparison, the GUE channel acts on a \emph{generic} $N \times N$ operator $A$ according to 
\begin{equation*}
    \varphi_\text{GUE}(A,t) = \frac{\mathcal{R}^{\text{U}}_2(t)-1}{(N+1)(N-1)}A + \frac{\left( N^2-\mathcal{R}^{\text{U}}_2(t)\right) \trace(A)}{N(N+1)(N-1)} \ident \, . 
\end{equation*}
In this sense, the noisy channel realizes pure decay when the operator $A$ is antisymmetric with respect to transposition, and realizes a depolarizing channel when $A$ is symmetric with respect to transposition. 
We note that \textT-even Hamiltonians $G$ are always symmetric with respect to transposition.

\section{Obtaining the two-point eigenvalue PDF}
\label{app:GOE two-point rho}
The onefold channel depends on the GOE spectral PDF $\rho_1(\bvec{\lambda})$~\eqref{eq:GaussianSpectralDensity} only through the two-point SFF~\eqref{appeq:generalSFF}. 
Importantly, the SFF is the Fourier transform of the two-eigenvalue marginal PDF $\rho^{(2)}_1(\lambda_1,\lambda_2$, which recovers from integrating the full spectral PDF $\rho_1(\bvec{\lambda})$ over all but two eigenvalues. 
Because the full PDF is permutation symmetric, we choose integrate all but the first two eigenvalues, without loss of generality. 
Moreover, using Dyson's theorem~\cite{MehtaRMT}, we find that 
\begin{equation}
\label{appeq:kernel det}
    \int \thed \lambda_3 \cdots \thed \lambda_N \, \rho^{\,}_1 (\bvec{\lambda}) = \frac{\det_{i,j=1,2} K(\lambda_i, \lambda_j)}{N (N-1)}
\end{equation}
where the quaternionic kernel $K$ is given by~\cite{MehtaRMT} 
\begin{equation} \label{appeq:kernel matrix}
    K(x,y) = \begin{pmatrix}
        \tilde{S}(x,y) & D(x,y)\\
        J(x,y) & \tilde{S}(y,x)
    \end{pmatrix}\; .
\end{equation}
Before making further progress, we first review the evaluation of determinants of quaternionic matrices, which are complicated by the fact that the individual matrix elements do not commute. 

\subsection{Evaluation of a quaternion determinant}
\label{app:quaternionDet}

Here we compute the determinant of an $N \times N$ matrix $M$ with quaternionic entries. 
Because each quaternion can be viewed as a $2 \times 2$ matrix object, one may also consider the ``flattened'' version of $M$, which is a $2N \times 2N$ matrix. 
For example, for $N =2$, the matrix $M$ is given by
\begin{equation}
    M = \begin{pmatrix}
        m_1 & m_2 \\
        m_3 & m_4
    \end{pmatrix}\;,
\end{equation}
where each $m_i$ is a quaternion,  and the flattened version is
\begin{equation}
    \tilde{M}= \begin{pmatrix}
        (m_1)_{11}&(m_1)_{12} & (m_2)_{11} & (m_2)_{12} \\
        (m_1)_{21}&(m_1)_{22} & (m_2)_{21} & (m_2)_{22} \\
        (m_3)_{11}&(m_3)_{12} & (m_4)_{11} & (m_4)_{11} \\
        (m_3)_{21}&(m_3)_{22} & (m_4)_{21} & (m_4)_{22}
    \end{pmatrix}\; .
\end{equation}
Next, we define a block-diagonal $2N \times 2N$ matrix $Z$ as the direct sum of $N$ copies of $\ii \sigma^y$. 
In other words, 
\begin{equation}
    Z = \begin{pmatrix}
        0&1& & & \\
        -1&0& & & \\
        & &\ddots & \\
        & & &0&1\\
        & & &-1&0        
    \end{pmatrix}\; .
\end{equation}
Next, if the quaternionic matrix $M$ is self-dual -- meaning that the $2N \times 2N$ matrix $Z \tilde{M}$ is antisymmetric -- then the determinant of $M$ is given in terms of the following Pfaffian~\cite{MehtaRMT},
\begin{equation}
    \det M = \pfaffian Z\tilde{M}\,.
\end{equation}
The matrix entering the orthogonal kernel determinant~\eqref{appeq:kernel det} is self-dual if both $D(x,y)$ and $J(x,y)$ are alternating functions, which we show to be the case in App.~\ref{app:proxy}. 
Applying the procedure described above to $K(x,y)$~\eqref{appeq:kernel matrix}, the quaternionic determinant~\eqref{appeq:kernel det} takes the explicit form
\begin{align}
    \det_{i,j=1,2} K(x,y) &= 
    \tilde{S}(x,x)\tilde{S}(y,y) - \tilde S(x,y)\tilde S(y,x) \notag \\
    &~~~~ + D(x,y)J(x,y)\,.~\label{appeq:twoPointPDFGOE}
\end{align}

\subsection{Expansion of the proxy functions} \label{app:proxy}
In adddition to the functions~\eqref{eq:FTsBlob} introduced in the main text, which are necessary for any $N$, we also need extra terms for odd $N$. These are  
\begin{align}
    \alpha(x) \coloneqq \begin{cases} 
    0 & \text{if }N\text{ is even} \\ 
 \varphi_{N-1}(x) / A_N  &\text{otherwise} 
\end{cases} \, , ~\label{appeq:alpha def}
\end{align}
and a closely related function
\begin{equation} \label{eq:u func}
    u(x)  \coloneq \int\limits_{-\infty}^{\infty} \thed t \, \varepsilon(x-t) \alpha(t) \, . 
\end{equation}
With this, the kernel $K(x,y)$~\eqref{eq:GOE_kernel} for the GOE is expressed in terms of the following proxy functions~\cite{MehtaRMT}:
\begin{subequations}\label{appeq:proxyFuncs}
\begin{gather}
\tilde{S}(x,y) \coloneqq S(x,y) + \alpha(x)\,, \\ 
S(x, y)  \coloneqq  S_U(x,y) +\left(\frac{N}{2}\right)^{1/2} \varphi_{N-1}(x) \int\limits_{-\infty}^{\infty} \thed t \, \varepsilon(y-t) \varphi_N(t) \, ,\\
S_U(x,y) \coloneqq \sum_{j=0}^{N-1} \varphi_j(x) \varphi_j(y)\, , \\
D(x, y)  \coloneqq -\partial_y S(x, y), \\
I(x, y)  \coloneqq \int\limits_{-\infty}^{\infty}\thed t \, \varepsilon(x-t) S(t, y)  \\
J(x, y)  \coloneqq I(x, y)-\varepsilon(x-y)+u(x)-u(y) \label{eq:J_Ndef} \, .
\end{gather}
\end{subequations}
We note that a typo in the definition of $J(x,y)$~\eqref{eq:J_Ndef} in Ref.~\cite{MehtaRMT} has been corrected above. The GSE proxy functions are identical in form, but are evaluated at $N = 2M +1$, where $M$ is the number of distinct eigenvalues.

We note that the functions $\alpha$, $S_U$, $S$, and $\tilde{S}$ are already expressed in terms of harmonic-oscillator eigenfunctions $\varphi_n(x)$~\eqref{eq:SHO functions} and their inner products. 
Next, we derive the function $D$ in terms of the functions $\varphi_n(x)$.
Differentiating $S(x,y)$ to obtain $D$ leads to
\begin{multline}\label{eq:D_step1}
    D(x, y)  =-\frac{\partial}{\partial y} S(x, y) = -\sum_{j=0}^{N-1} \varphi^{\vpp}_j(x) \varphi^{\prime}_j(y)\\-\left(\frac{N}{2}\right)^{1 / 2} \varphi_{N-1}(x) \int\limits_{-\infty}^{\infty} \thed t\, \left( \partial_{y}\varepsilon(y-t) \right) \varphi_N(t) \, .~
\end{multline}
First, we note that the integral over $t$ evaluates to $\varphi_N(y)/2$. Next, the harmonic-oscillator eigenfunctions $\varphi_j(x)$~\eqref{eq:SHO functions} inherit a derivative relation from the Hermite polynomials $H_j(x)$:
\begin{equation}
    \partial_{y}\varphi_j(y) = \sqrt{\frac{j}{2}}\varphi_{j-1}(y) -\sqrt{\frac{j+1}{2}}\varphi_{j+1}(y) \, ,
\end{equation}
for $j > 0$. 
To simplify the sum in the expression for $D(x,y)$~\eqref{eq:D_step1}, we extend the relation above to $j=0$ by introducing the ``dummy'' function $\varphi_{-1}(x) = 0$, which does not contribute to $\partial_y\varphi_0(y)$. 
In this way, we recover
\begin{align*}
    D(x, y) =   \sum_{j=0}^{N-2} \sqrt{\frac{j+1}{2} } \left(\varphi_j(x)\varphi_{j+1}(y) - \varphi_{j+1}(x)\varphi_{j}(y) \right) \, ,
\end{align*}
where we used the fact that the ``dummy'' term $\varphi_{-1}$ is zero. 

\section{Fourier transform of the two-point eigenvalue PDF}
\label{app:FTs}

The only terms left to evaluate to compute $\kappa$ are~\eqref{eq:YFT} and~\eqref{eq:ZFT}. Both of them contain Fourier transforms of the harmonic-oscillator eigenfunctions $\varphi_j(x)$ \eqref{eq:SHO functions}, which are merely scaled under the Fourier transform -- i.e.,
\begin{equation}\label{appeq:HermiteFT}
    W_m(p) \coloneqq \int \thed x \, \ee^{\ii p x}\ee^{-\frac{x^2}{2}}H_m(x) = \ii^{m}\ee^{-\frac{p^2}{2}}H_m(p)\; \, ,
\end{equation}
for some momentum $p \in \Reals$.

We begin with the easier \eqref{eq:ZFT}. We inverse Fourier transform the sign function, obtaining 
\begin{align}\label{appeq:wideZFT}
        Z_{m,n}(t) 
        &=
        \frac{-i c_n c_m}{2\pi}
        \int \thed \omega \frac{1}{\omega}
        W_m(\omega+t) W_n(-(\omega+t))
        \\
        &=
        \frac{-i c_n c_m}{2\pi} (\ii)^{m+n}(-1)^n
        \int \thed \omega \frac{1}{\omega-t}
        e^{-\omega^2}H_m(\omega)H_n(\omega)\notag
    \end{align}
where we used \eqref{appeq:HermiteFT}. Due to the divergences in the integrand, the integral over $\omega$ is understood as its principal value (split at the discontinuities by a width,  which is then taken to zero). 
This can be simply evaluated using a generating function  
\begin{equation}\label{appeq:xiGFC}
    \xi(\alpha, \beta,t) = \int \thed \omega \frac{1}{\omega-t} \ee^{2 \omega \alpha-\alpha^2}\ee^{2 \omega \beta-\beta^2} \ee^{-\omega^2}\;,
\end{equation}
such that
\begin{equation}
   Z_{m,n} =\frac{-i c_n c_m}{2\pi} (\ii)^{m+n}(-1)^n \partial_\alpha^{m}\partial_\beta^n\,\xi(\alpha,\beta,t)|_{\alpha,\beta = 0}\;.
\end{equation}
This function can be integrated by completing a square and a shift, yielding,
\begin{equation}
    \xi(\alpha, \beta,t) =-\pi\ee^{2\alpha\beta} \frac{1}{\pi}\int \thed \omega \frac{1}{t-(\alpha+\beta)-\omega}  \ee^{-\omega^2}\;.
\end{equation}
We evaluate the Hilbert transform to obtain 
\begin{equation}
    \xi(\alpha, \beta) = -2\sqrt{\pi}e^{2\alpha\beta}F(t-(\alpha+\beta))\;.
\end{equation}
where $
F(x) = \ee^{-x^2}\int_{\vspace{1mm}0}^x \thed y\,\ee^{y^2} = \sqrt{\pi}/2\, \ee^{-x^2} \erfi{x}
$ is the Dawson function. One can obtain a closed form expression for $\eqref{appeq:wideZFT}$ using the Leibniz rule, however this does not yield a simpler result.

The last term to be evaluated is \eqref{eq:YFT}. We again begin with the inverse FT of the sign function 
\begin{widetext}
    \begin{align}\label{appeq:wideYFT}
        Y_{m,n}(t)
        &=
        \frac{-\ii c_n c_m}{2 \pi} \int_\text{PV} \thed \omega \frac{1}{\omega}  \int\, \thed x\, \ee^{\ii x(t+\omega)} H_{m}(x)e^{-x^2/2} \int_{-\infty}^{\infty} \thed y\,H_m(y)e^{-\ii y\omega}e^{-y^2/2}\notag \\
        &=
        \frac{-\ii c_n c_m}{2 \pi}(\ii)^{m+n}(-1)^n 
        \int_\text{PV} \thed \omega \frac{1}{\omega}  
        H_{m}(t+\omega)e^{-(t+\omega)^2/2} 
        H_n(\omega)e^{-\omega^2/2}
        \,.
    \end{align}
\end{widetext}
We again build a generating function. The integrals can be obtained from 
\begin{equation}
    \Psi(\alpha, \beta, t) = e^{-t^2/4}\ee^{(\alpha - \beta) t}\xi(\alpha, \beta, \frac{t}{2})\, ,
\end{equation}
such that 
\begin{equation}
    Y_{m,n} = \frac{-\ii c_n c_m}{2 \pi}(\ii)^{m+n}(-1)^n \partial_\alpha^m \partial_\beta^n\, \Psi(\alpha, \beta, t) |_{\alpha, \beta  =0}\,.
\end{equation}
Since the generating functions $\xi$ and $\Psi$ are related by a simple multiplication, evaluation of $Z_{m,n}$s facilitates all the computation of the $Y_{m,n}$s, as the derivatives of $\ee^{(\alpha-\beta) t}$ are trivial. This concludes the needed integrals in evaluation of \eqref{eq:FTsBlob}, and hence the \eqref{eq:O kappa}. 

We can find further simplifications in evaluation of the spectral form factor $\eqref{eq:kappaO_2}$. The last term is
\begin{equation}
    \text{ZZ term} =\left(
        \sum_{j=0}^{N-1}
        \sqrt{\frac{j+1}{2} }
        [Z_{j,j+1}(t)
         - Z_{j+1,j}(t)] 
        \right)\,,
\end{equation}
which upon invoking the generating function form, can be expressed as 
\begin{multline*}
    \text{ZZ term} =\frac{-1}{4\pi^{3/2}}(\partial_\alpha+\partial_\beta)\sum_{j=0}^{N-1}\frac{(\frac{1}{2}\partial_\alpha \partial_\beta)^j}{j!} \xi(\alpha,\beta,t)|_{\alpha,\beta=0}\\= \frac{-1}{4\pi^{3/2}}(\partial_\alpha+\partial_\beta)\frac{\Gamma(N,\frac{1}{2}\partial_\alpha \partial_\beta)}{(N-1)!}\exp\left(\frac{\partial_\alpha \partial_\beta}{2}\right) \xi(\alpha,\beta,t)|_{\alpha,\beta=0}\,,
\end{multline*}
where $\Gamma(N, x) = \int_x^\infty\thed y\,  y^{N-1}e^{-y}$ is the (lower) incomplete Gamma function. 
This is very convenient, since the evaluation of the full ZZ term is very rapid. A tabulated evaluation of $\sim 2N$ derivatives (the $j=N-1$ term in the sum) immediately yields all the other terms in the series. 

\bibliography{refs}

\end{document}